\documentclass[preprint,12pt]{elsarticle}
\usepackage{xcolor}
\usepackage{microtype}
\usepackage{subcaption}

\usepackage{amssymb}
\usepackage{amsmath}
\usepackage{tabularx}
\usepackage[section]{placeins}
\usepackage{caption}
\usepackage{graphicx}
\usepackage{booktabs}
\usepackage{siunitx}
\usepackage{makecell}
\usepackage{bm}
\usepackage{amsmath}

\usepackage[hidelinks]{hyperref}

\begin{document}

\begin{frontmatter}

\title{{Bayesian Calibration and Uncertainty Quantification of a Coupled Thermal--Hydraulic and Neutron Kinetics Model for the OECD BWR Turbine Trip Benchmark}}

\author[uw]{Zikang Yao\corref{cor1}}
\author[uw]{Eugene Yee}
\author[uw]{Fue-Sang Lien}
\cortext[cor1]{Corresponding author. Email: z24yao@uwaterloo.ca}

\affiliation[uw]{
    organization={Department of Mechanical and Mechatronics Engineering, University of Waterloo},
    addressline={200 University Avenue West},
    city={Waterloo},
    postcode={N2L 3G1},
    state={Ontario},
    country={Canada}
}

\begin{abstract}

{
Plant transient measurements constrain a coupled reactor model through responses that depend on both neutronic feedback and thermal--hydraulic processes. This study applies Bayesian inverse uncertainty quantification to the OECD boiling water reactor Turbine Trip 2 (TT2) benchmark using a Flownex SE network coupled to six-group point kinetics. Feedback, thermal-resistance, and bypass-valve parameters are calibrated against the transient observations using a Gaussian likelihood with an output-dependent residual variance. Calibration brings the vessel-pressure response closer to the measurements, particularly at later times, and reduces the late-time spread of the propagated responses. The power response changes differently: the interval around the peak broadens. Deterministic parameter variations distinguish effects on the power excursion from those on the subsequent pressure evolution. Fuel-temperature feedback and thermal resistance affect the peak, while steam-line length and bypass-valve settings also change the timing and shape of the pressure response. Changing the valve formulation at fixed parameter values alters both outputs, showing that the interpretation of calibrated parameters depends on the assumed steam-discharge model. The results demonstrate how power and pressure measurements constrain different aspects of a reduced-order coupled model and why calibration should be assessed across transient features rather than by a single measure of uncertainty reduction.
\par}

\end{abstract}


\end{frontmatter}

\section{Introduction}

{
Reliable reactor transient predictions require the interaction between neutron kinetics and thermal hydraulics to be represented together. Changes in fuel temperature and coolant conditions alter reactivity and fission power, while the resulting heat release changes the thermal--hydraulic response. The treatment of this feedback is central to coupled reactor analysis, including the exchange of states between solvers and the resolution of their different time scales~\cite{IvanovAvramova2007,RagusaMahadevan2009}. A boiling water reactor (BWR) turbine trip provides a particularly demanding example: rapid valve closure generates a pressure disturbance that changes core void conditions and neutron power. The OECD turbine-trip benchmark uses measurements from Peach Bottom-2 to assess these interacting core and plant responses~\cite{Solis2001BWRBenchmark}.

The benchmark separates calculations with prescribed power from calculations of the coupled transient. Its first exercise examines the thermal--hydraulic system response with a specified power history, whereas the third examines the interaction between the core and the plant over the complete event~\cite{Akdeniz2005TT2,NEA2010TT4}. This distinction matters when assessing a model: reproducing pressure under an imposed power input does not test the same feedback processes as predicting power and pressure simultaneously. Coupled calculations have established a basis for analysing these processes, but their predictions still depend on uncertain feedback coefficients, heat-transfer relations, and discharge characteristics. Confidence in the calculated response therefore requires uncertainty assessment in addition to comparison of nominal trajectories~\cite{RoyOberkampf2011}.

Forward uncertainty quantification (FUQ) propagates assigned input distributions through a model; inverse uncertainty quantification (IUQ) uses observations to constrain those distributions. Bayesian calibration provides a framework for combining prior information, measurements, and a description of the mismatch between model and experiment~\cite{KennedyOHagan2001}. In nuclear thermal hydraulics, IUQ has developed through frequentist, Bayesian, and experiment-based approaches, with different requirements for data and computational effort~\cite{Wu2021Survey}. Shrestha and Kozlowski~\cite{Shrestha2016EM} used expectation--maximization within a Bayesian framework to estimate input-model uncertainty, while Hu and Kozlowski~\cite{Hu2016BFBT} investigated parameter inference for TRACE using BWR Full-size Fine-mesh Bundle Test (BFBT) data. These studies address the need to support input uncertainty assignments with experimental evidence rather than relying solely on prescribed ranges.

The experimental basis of IUQ has also broadened from individual processes to interacting phenomena. Separate-effect tests help isolate selected mechanisms, whereas combined- and integral-effect tests retain interactions that cannot always be separated in a system transient~\cite{Wu2021Survey,NEA2023SAPIUM}. The PREMIUM benchmark compared approaches to reflood-model uncertainty quantification and demonstrated substantial dependence on methodological and user choices~\cite{skorek2019premium}. SAPIUM subsequently developed guidance linking experimental-database assessment, model selection, inference, and validation~\cite{Baccou2019NURETH,NEA2023SAPIUM}. Within this development, Damblin and Gaillard~\cite{damblin2020bayesian} extended CIRCE to nonlinear closure relationships using Bayesian inference and Gaussian process emulators; Perret et al.~\cite{Perret2022Reflood} considered reflood experiments with varying boundary conditions; and Xie et al.~\cite{Xie2025CriticalFlow} used hierarchical inference to account for groups of critical-flow experiments with different geometries. The inferred uncertainty consequently depends on both the physical processes represented and the experimental conditions available for calibration.

Repeated simulator evaluations remain a practical obstacle as the calibrated model becomes more detailed. Wu et al.~\cite{Wu2018ModularTheory,Wu2018ModularTRACE} developed a modular Bayesian approach using Gaussian process emulators and applied it to TRACE with BFBT void-fraction measurements, explicitly accounting for model discrepancy. At the system level, Yao et al.~\cite{YAO2026140531} combined Bayesian optimization with gradient-free sampling for full-transient IUQ of the Natural Circulation Experiment (NACIE). NACIE couples liquid-metal circulation, rod heating, and heat removal within an experimental loop~\cite{Coccoluto2011NACIE}. Such facilities provide physical measurements of interacting thermal--hydraulic processes. Their electrical heaters, however, supply an externally imposed heat input rather than heat generated by a fission chain reaction. The distinction relevant here is therefore not simply between separate- and integral-effect experiments, but whether the observations include the two-way feedback between neutron power and thermal--hydraulic conditions.

Coupled neutron-kinetics and thermal--hydraulic IUQ has itself been demonstrated in numerical studies. Wu and Kozlowski~\cite{Wu2017CoupledPCE} calibrated a point-kinetics model with lumped thermal--hydraulic feedback using polynomial-chaos surrogates and synthetic observations. That work establishes the feasibility of inferring parameters within a coupled model. Applying the approach to measured plant transients introduces a different assessment: parameter adjustments must reproduce observations generated by the physical reactor, with experimental uncertainty and model simplifications both contributing to the mismatch. The Peach Bottom-2 turbine-trip measurements provide this setting because the measured power excursion and pressure evolution arise from the interaction of the fission core with the steam and coolant systems~\cite{Solis2001BWRBenchmark,NEA2010TT4}.

In this setting, neutronic and thermal--hydraulic parameters cannot be interpreted independently of their coupled effects. A heat-transfer adjustment changes fuel temperature and hence Doppler feedback as well as energy delivery to the coolant; a valve adjustment changes pressure and, through coolant feedback, the power response. Different adjustments can therefore compensate in one output while producing distinguishable changes in another. Studies of Bayesian IUQ show that parameter identifiability depends on sensitivity to the selected observations and on the treatment of discrepancy~\cite{Wu2019Identifiability,Wu2018ModularTheory}. For the turbine-trip problem, examining power and pressure together provides a way to assess these differing effects. Calibration should accordingly be evaluated through changes in transient agreement and response spread, rather than an expectation that every output interval must become narrower.

The present study applies Bayesian IUQ to a Flownex SE thermal--hydraulic network coupled to six-group point kinetics using measurements from the Peach Bottom-2 Turbine Trip 2 (TT2) event. Power is calculated by the kinetics model and returned to the thermal--hydraulic network, whose fuel-temperature and coolant-density states update reactivity. Feedback, thermal-resistance, and bypass-valve parameters are inferred within this coupled calculation. Prior and posterior response ensembles are compared against the measured power and vessel pressure, and parameter perturbations and alternative valve formulations are examined to interpret the resulting changes. The contribution is a plant-data-based calibration and uncertainty assessment of the coupled transient response, extending the experimental-loop setting of thermal--hydraulic IUQ to a measured event involving neutron-kinetics feedback. The point-kinetics representation permits repeated coupled simulations while limiting the assessment to global responses rather than spatial neutron-flux redistribution.
\par}

\section{OECD BWR Turbine Trip 2 Benchmark}

{
The OECD BWR turbine trip benchmark uses plant measurements from Peach Bottom 2 (PB2), a General Electric BWR/4 reactor, to assess the coupling between core behavior and the thermal--hydraulic system~\cite{Solis2001BWRBenchmark}. The present study considers the TT2 event.
\par}

The PB2 reactor operates at a rated thermal power of approximately 3293 MWt. In a boiling water reactor, the reactor core, coolant circulation, and steam generation are integrated within the reactor pressure vessel. Feedwater enters the vessel and flows upward through the reactor core, where heat generated by nuclear fission partially converts the coolant into steam. The generated steam is separated inside the vessel and transported through the main steam lines to the turbine system.

\begin{figure}
        \centering
        \includegraphics[width=1\linewidth]{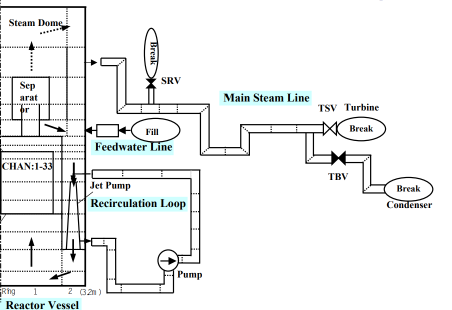}
        \caption{PB2 system diagram  \cite{Utsuno2003BWR}
}
        \label{fig:oecd system diagram}
    \end{figure}

{
Figure~\ref{fig:oecd system diagram} shows the reactor pressure vessel, core, recirculation system, main steam lines, and feedwater system. Recirculation pumps and internal jet pumps maintain coolant flow through the core, affecting both void conditions and heat removal. Steam passes from the vessel to the turbine through the main steam lines, while feedwater returns to the vessel. Additional instrumentation installed for the turbine-trip tests recorded pressure, flow, and in-core neutron signals. These measurements describe the valve-driven pressure disturbance and the associated power excursion.
\par}

{
The benchmark is organized into three exercises with different prescribed inputs and coupling requirements~\cite{Solis2001BWRBenchmark}. The first examines the system thermal--hydraulic response with a prescribed power history and fixed axial power shape. The second examines core neutronics with prescribed thermal--hydraulic boundary conditions. The third addresses the coupled core--plant transient. These exercises distinguish the response of each subsystem from the feedback that develops when power and thermal--hydraulic conditions evolve together.

Here, a one-dimensional thermal--hydraulic network is coupled to spatially lumped point kinetics. This reduced representation retains feedback between global power, fuel temperature, and coolant conditions while making repeated simulations feasible for probabilistic analysis. It does not resolve the spatial neutron-flux redistribution or detailed core heterogeneity represented by three-dimensional core models.
\par}

\subsection{Flownex SE Thermal-Hydraulics Model}

{
The Flownex SE model represents the main flow paths and heat-transfer regions using pipes, valves, tanks, branches, and junctions. Component characteristics and boundary conditions are based on the TT2 benchmark. The network supplies the thermal--hydraulic states used to calculate reactivity feedback and receives the power calculated by the kinetics solver.
\par}

{
For a control volume, the mass balance is written as
}
\begin{equation}
\frac{d}{dt}(\rho V) + \sum \dot{m}_{out} - \sum \dot{m}_{in} = 0,
\end{equation}
where $\rho$ is the fluid density, $V$ is the control volume, and $\dot{m}$ denotes the mass flow rate across the control-volume boundaries.

{
For a fixed-area segment, an integral momentum balance expresses the contributions of momentum transport, pressure, gravity, and hydraulic losses:
\begin{equation}
\frac{d}{dt}(\rho V u)=\sum_{\mathrm{in}}\dot m u-\sum_{\mathrm{out}}\dot m u+A(p_{\mathrm{in}}-p_{\mathrm{out}})-\rho g A\Delta z-A\Delta p_{\mathrm{loss}}.
\end{equation}
Here, $u$ is axial velocity, $A$ is flow area, and $\Delta z$ is the outlet elevation relative to the inlet. This control-volume expression summarizes the balance underlying the network representation. The hydraulic pressure loss comprises distributed and local contributions,
\par}
\begin{equation}
\Delta p_{\mathrm{loss}}
=
f\frac{L}{D}\frac{\rho u^{2}}{2}
+
K\frac{\rho u^{2}}{2},
\end{equation}
{
where $f$ is the friction factor, $L$ is the flow-path length, $D$ is the hydraulic diameter, and $K$ is the local loss coefficient. The friction factor is distinct from the residual-error scale denoted by $f$ in the Bayesian model below.
}

{
For a fixed control volume, neglecting kinetic and potential energy contributions, an enthalpy balance can be expressed as
\begin{equation}
\frac{d}{dt}(\rho V h)=\sum_{\mathrm{in}}\dot m h-\sum_{\mathrm{out}}\dot m h+\dot Q+V\frac{dp}{dt},
\end{equation}
where $h$ is specific enthalpy and $\dot Q$ is the net heat input. The convective heat-transfer relation is
\begin{equation}
\dot Q=h_c A_h(T_{\mathrm{wall}}-T_{\mathrm{fluid}}),
\end{equation}
where $h_c$ is the heat-transfer coefficient and $A_h$ is the heat-transfer area.
}

{
The fuel-rod model represents heat storage and radial heat transfer through the fuel, gap, and cladding. The property correlations and coefficients below follow the benchmark material-property specification~\cite{Solis2001BWRBenchmark}.
}

The fuel density is expressed as
\begin{equation}
\rho = f_{\mathrm{TD}}
\left[
(1-f_{\mathrm{PuO_2}})\rho_{\mathrm{UO_2}}
+
f_{\mathrm{PuO_2}}\rho_{\mathrm{PuO_2}}
\right],
\end{equation}
where $f_{\mathrm{TD}}$ is the fraction of theoretical density and $f_{\mathrm{PuO_2}}$ is the plutonium fraction. This formulation accounts for the effect of fuel composition and packing density on the effective fuel material density.

The fuel specific heat capacity is calculated by a temperature-dependent correlation of the form
\begin{equation}
C_p
=
15.496
\left[
\frac{b_1 b_2 \exp(b_4/T)}
{T^2\left(\exp(b_4/T)-1\right)^2}
+
2b_2T
+
\frac{b_3b_5}{b_6T^2}\exp(-b_5/b_6T)
\right],
\end{equation}
{
where $T$ is fuel temperature and $b_i$ are the empirical coefficients listed in Table~\ref{tab:fuel_prop}. The temperature dependence of heat capacity determines how fuel heat storage changes during the transient.
\par}

{The fuel thermal conductivity is represented by a piecewise function of temperature. For $T_c \le T_1$,}
\begin{equation}
k
=
c
\left[
\frac{c_1}{c_2+T_c}
+
c_3\exp(c_4T_c)
\right],
\end{equation}
whereas for $T_c > T_1$,
\begin{equation}
k
=
c
\left[
c_5
+
c_3\exp(c_4T_c)
\right],
\end{equation}
where $T_c$ is the temperature in Celsius and $c$ is a correction factor accounting for fuel density effects. These expressions are used to capture the reduction and nonlinear evolution of fuel conductivity over the relevant temperature range during the transient.
The detailed thermo-physical property coefficients used in the above correlations
are summarized in Table~\ref{tab:fuel_prop}.

Heat transfer across the fuel--cladding gap is represented by an effective constant gap conductance:
\begin{equation}
K_{\mathrm{gap}}=4542.56 \ \mathrm{W/m^2\cdot K}.
\end{equation}
This term provides an effective description of the thermal resistance between the fuel surface and the inner cladding wall and links the fuel conduction model to the cladding heat transfer model.

For the cladding, simplified temperature-dependent material properties are employed. The cladding density is assumed constant:
\begin{equation}
\rho = 6551.4 \ \mathrm{kg/m^3},
\end{equation}
while the cladding thermal conductivity is expressed as a polynomial function of temperature:
\begin{equation}
k=a_0+a_1T+a_2T^2+a_3T^3,
\end{equation}
{
where $a_i$ are empirical coefficients listed in Table~\ref{tab:clad_prop}. The fuel-rod heat-transfer model is embedded in the hydraulic network to couple the stored thermal energy to the coolant response.
}

\begin{table}[h]
\centering
\caption{{Fuel thermo-physical property coefficients for UO$_2$ fuel~\cite{Solis2001BWRBenchmark}.}}
\label{tab:fuel_prop}
\begin{tabular}{ccc}
\hline
Parameter & Value & Unit \\
\hline
$f_{\mathrm{TD}}$ & 0.95 & -- \\
$f_{\mathrm{PuO_2}}$ & 0.0 & -- \\
$\rho_{\mathrm{UO_2}}$ & $1.097 \times 10^4$ & kg/m$^3$ \\
$\rho_{\mathrm{PuO_2}}$ & $1.146 \times 10^4$ & kg/m$^3$ \\
\hline
$b_1$ & 19.145 & -- \\
$b_2$ & $7.8473 \times 10^{-4}$ & K$^{-1}$ \\
$b_3$ & $5.6437 \times 10^6$ & J/kg \\
$b_4$ & 535.285 & K \\
$b_5$ & 37694.6 & K \\
$b_6$ & 1.987 & -- \\
\hline
$c_1$ & 40.4 & W/m-K \\
$c_2$ & 464.0 & $^\circ$C \\
$c_3$ & $1.216 \times 10^{-4}$ & W/m-K \\
$c_4$ & $1.867 \times 10^{-3}$ & $^\circ$C$^{-1}$ \\
$c_5$ & 0.0191 & W/m-K \\
$c_6$ & 2.58 & -- \\
$c_7$ & $-5.8 \times 10^{-4}$ & $^\circ$C$^{-1}$ \\
$T_1$ & 1650.0 & $^\circ$C \\
\hline
$K_{\mathrm{gap}}$ & 4542.56 & W/m$^2$K \\
\hline
\end{tabular}
\end{table}

\begin{table}[h]
\centering
\caption{{Zircaloy cladding thermo-physical properties~\cite{Solis2001BWRBenchmark}.}}
\label{tab:clad_prop}
\begin{tabular}{ccc}
\hline
Parameter & Value & Unit \\
\hline
$\rho$ & 6551.4 & kg/m$^3$ \\
\hline
$a_0$ & 7.51 & W/m-K \\
$a_1$ & $2.09 \times 10^{-2}$ & W/m-K$^2$ \\
$a_2$ & $-1.45 \times 10^{-5}$ & W/m-K$^3$ \\
$a_3$ & $7.67 \times 10^{-9}$ & W/m-K$^4$ \\
\hline
\end{tabular}
\end{table}

\subsection{Neutron Kinetics Model}

{
A six-group point kinetics model describes the time-dependent global power. This approximation reduces the cost of repeated coupled simulations by omitting spatial neutron-flux redistribution.
}

The time evolution of the normalized reactor power $P(t)$ is given by
\begin{equation}
\frac{dP(t)}{dt}
=
\frac{\rho(t)-\beta}{\Lambda}P(t)
+
\sum_{i=1}^{6}\lambda_i C_i(t),
\end{equation}
where $\rho(t)$ is the total reactivity, $\beta$ is the total delayed neutron fraction, $\Lambda$ is the prompt neutron generation time, $\lambda_i$ is the decay constant of delayed neutron precursor group $i$, and $C_i(t)$ is the corresponding precursor concentration.

The delayed neutron precursor concentrations are governed by
\begin{equation}
\frac{dC_i(t)}{dt}
=
\frac{\beta_i}{\Lambda}P(t)
-
\lambda_i C_i(t),
\qquad i=1,2,\ldots,6,
\end{equation}
where $\beta_i$ is the delayed neutron fraction associated with group $i$, and the total delayed neutron fraction is defined as $\beta=\sum_{i=1}^{6}\beta_i$. The values used in this study are $\beta_i = [0.000215,\, 0.001424,\, 0.001274,\, 0.002568,\, 0.000748,\, 0.000273]$, resulting in $\beta \approx 0.00650$\cite{keepin1965}.

In the present model, the total reactivity consists of an externally imposed component and feedback effects associated with fuel temperature and coolant density, expressed as
\begin{equation}
\rho(t)=\rho_{\mathrm{ext}}(t)+\alpha_D\left(T_f-T_{f,0}\right)+\alpha_c\left(\rho_m-\rho_{m,0}\right),
\end{equation}
where $\rho_{\mathrm{ext}}(t)$ represents the externally imposed reactivity, $\alpha_D$ is the Doppler reactivity coefficient, and $\alpha_c$ is the coolant density reactivity coefficient. Here, $T_f$ denotes the instantaneous fuel temperature and $\rho_m$ is the coolant mixture density, while $T_{f,0}$ and $\rho_{m,0}$ correspond to their initial steady-state values. In BWR systems, the dominant coolant feedback is governed by density (or equivalently void fraction) variations rather than temperature, reflecting the effects of two-phase flow and changes in neutron moderation.

{
Fuel-temperature and coolant-density feedback connect the thermal--hydraulic states to the kinetics equations. The coefficients represent an effective response of the core within the point kinetics approximation. Their calibration therefore concerns the global TT2 response rather than local fuel-assembly or neutron-flux behavior.
\par}

{
\subsection{Coupling procedure}
Flownex SE exchanges states with a Python point kinetics solver through its application programming interface at each coupling time step. The kinetics calculation supplies fission power as a heat source to the thermal--hydraulic model. The updated fuel temperature and coolant mixture density are returned to the kinetics calculation to evaluate the feedback terms in the reactivity equation. Heat storage and heat transfer are represented using a representative fuel rod, and the rod power is scaled by the total number of fuel rods to obtain core power. Thus, changes in heat generation modify the thermal--hydraulic states, and those states in turn modify the subsequent kinetics response.
\par}

\subsection{Measured Quantities of Interest and Sources of  Uncertainty}

{
The principal responses examined are core power normalized to rated thermal power and pressure at the top of the reactor vessel. Turbine-side pressure and core flow provide additional descriptions of the event. Vessel pressure records the system response to the steam-discharge disturbance, whereas normalized power describes the resulting neutronic response.

The reported power history is inferred from in-core neutron measurements rather than measured directly as thermal output. Local power range monitors (LPRMs), distributed at different axial and radial locations, provide signals related to local neutron flux and detector response. Inferring global power from these signals requires spatial aggregation and calibration against known operating conditions. The comparison here uses power normalized to the rated thermal power, consistent with the benchmark representation.

Power-measurement uncertainty arises from detector calibration, the limited spatial sampling of the neutron field, and conversion of the detector signals to global power. Instrument response time and signal processing can also affect the recorded excursion. A relative uncertainty of $5\%$ is assigned to normalized power in this analysis, to account for these sources. This is an adopted analysis value, not a separately established TT2 instrument specification.
\par}

{
Pressure at the top of the vessel characterizes the steam-dome response as the disturbance from the main steam line reaches the reactor. Turbine-side pressure, measured upstream of the turbine inlet, describes the disturbance closer to its origin. Their different locations help distinguish initiation of the pressure rise from its propagation into the vessel. A relative measurement uncertainty of $0.05\%$ is assigned to each pressure signal.

Core flow affects coolant residence time, heat removal, and core mixture density. The benchmark flow is inferred from plant instrumentation through calibration relationships, rather than measured as a direct local velocity throughout the core. A relative uncertainty of $5\%$ is assigned to this quantity. The pressure and flow uncertainty values are analysis assumptions and are distinct from the additional output-dependent residual variance introduced below.
\par}

\section{Uncertainty Quantification Framework}
\subsection{Uncertain Input Parameters and Prior}

{
The Doppler coefficient describes the reactivity response to fuel-temperature changes. Increasing fuel temperature broadens the absorption resonances of $^{238}$U and introduces negative feedback, opposing the power excursion associated with pressure-driven void collapse in TT2. The coefficient is treated as an effective parameter within the spatially lumped kinetics model.

Table~\ref{tab:oecd-prior-std} specifies a nominal coefficient magnitude of $2.37\times10^{-3}\beta\approx1.54\times10^{-5}$ for $\beta=0.00650$. The numerical choice follows the lumped-model reference~\cite{lumped_kinetics_th_small_reactors}; it is not a direct measurement of the TT2 core coefficient. The Gaussian prior scale is one quarter of this magnitude, so an interval of two standard deviations on either side of its location corresponds to $\pm50\%$ of the nominal magnitude before truncation. The numerical prior is restricted to positive values.
\par}

{
The coolant feedback coefficient describes the reactivity response to changes in coolant mixture density. During the turbine trip, the pressure rise promotes void collapse, increasing mixture density and introducing positive reactivity in the adopted BWR feedback description. Conversely, reduced density corresponds to increased void fraction and reduced moderation. This mechanism connects the steam-system disturbance to the initial power excursion.

The present reduced-order coupling uses mixture density because void fraction is not supplied as a primary feedback state in the adopted Flownex implementation. The available reference information is instead expressed in terms of void reactivity. The density-based coefficient is estimated by relating void fraction to effective two-phase mixture density, using the void-reactivity information of Slavickas et al.~\cite{slavickas2016vrc}. The resulting prior location is $9\times10^{-4}$, with Gaussian scale $2.25\times10^{-4}$ and a positive-value constraint. This estimate provides a prior for an effective feedback parameter rather than a directly measured TT2 density coefficient. Its uncertainty reflects the use of a reduced feedback relation and the conversion from void-based information.
\par}

{
The multiplier $r_{\mathrm{th}}$ scales the nominal fuel-to-coolant thermal resistance, $R_{\mathrm{eff}}=r_{\mathrm{th}}R_{\mathrm{nom}}$. It represents uncertainty in the aggregate path through the fuel, gap, cladding, and coolant interface. Changing this resistance alters fuel heat storage and energy transfer to the coolant, and hence both temperature feedback and the thermal--hydraulic response. Its Gaussian prior has location 1.0 and scale 0.25, restricted to positive values.
\par}

{
The turbine bypass valve parameter $f_{\mathrm{TBV}}$ represents an adjustment to the bypass-flow relation. Its Gaussian prior has location 1.0 and scale 0.25, restricted to positive values. Through the discharge response, this parameter affects the vessel-pressure evolution and its coupling to core power.
\par}
\begin{table}[tbp]
\centering
\caption{Prior distributions for selected uncertain parameters in the OECD BWR TT2 model. Gaussian priors are defined by their mean and standard deviation.}
\label{tab:oecd-prior-std}
\begin{tabular}{l c c c p{4cm}}
\hline
Parameter & Units & Mean & Std. Dev. & Description \\ [0.5ex]
\hline

$\alpha_D$ & ---
& $1.54 \times 10^{-5}$
& $0.385 \times 10^{-5}$
& Doppler reactivity coefficient \\

$\alpha_c$ & ---
& $9.0 \times 10^{-4}$
& $2.25 \times 10^{-4}$
& coolant density reactivity coefficient \\

$r_{\mathrm{th}}$ & ---
& 1.0
& 0.25
& thermal resistance scaling factor \\

$f_{\mathrm{TBV}}$ & ---
& 1.0
& 0.25
& turbine bypass valve resistance scaling factor \\

\hline
\end{tabular}
\end{table}

\subsection{{Forward propagation of prior uncertainty}}
{
FUQ establishes a baseline conditional on the assigned input distributions. Samples $\{\boldsymbol{\psi}^{(i)}\}_{i=1}^{N_s}$ are drawn from the joint prior and propagated through the coupled simulator. The resulting response ensemble $\mathbf{z}(t,\boldsymbol{\psi}^{(i)})$ is summarized by its mean and pointwise 5th and 95th percentiles. The figures report normalized core power and vessel-top pressure. These intervals describe the variation induced by sampled inputs; they are not simultaneous uncertainty bands for an entire transient.
}
\subsection{Bayesian framework for inverse uncertainty quantification}
{
Bayesian IUQ uses the TT2 observations to update the uncertain inputs. Let $\mathbf{z}(t,\boldsymbol{\psi})$ and $\mathbf{z}^{\mathrm{exp}}(t)$ denote the calculated and measured responses. The inferred vector $\boldsymbol{\psi}$ contains the physical calibration parameters and the residual scale $f$, or its logarithmic parameterization.
\par}

The relationship between model prediction and experimental data is expressed as
\begin{equation}
\mathbf{z}^{\mathrm{exp}}(t)=\mathbf{z}(t,\boldsymbol{\psi})+\boldsymbol{\epsilon}(t),
\end{equation}
where $\boldsymbol{\epsilon}(t)$ denotes the residual term accounting for both experimental uncertainty and model discrepancy. In the present Bayesian formulation, the residual term is modeled as a zero-mean Gaussian random vector,
\begin{equation}
\boldsymbol{\epsilon}(t)\sim \mathcal{N}\left(0,\mathbf{\Sigma}\right),
\end{equation}
where the total covariance is decomposed as
\begin{equation}
\mathbf{\Sigma}=\mathbf{\Sigma}_{\mathrm{exp}}+\mathbf{\Sigma}_{\mathrm{mod}},
\end{equation}
{
The covariance terms $\mathbf{\Sigma}_{\mathrm{exp}}$ and $\mathbf{\Sigma}_{\mathrm{mod}}$ represent measurement uncertainty and an additional residual variance, respectively. Both are taken as diagonal across the $N$ included observations. Each index $k$ identifies a measured variable and its sampling time. The additional standard deviation is assumed proportional to the positive model output,
}
\begin{equation}
\sigma_{\mathrm{mod},k}=f\,z_k(t,\boldsymbol{\psi}),
\end{equation}
{
where $f>0$ is a dimensionless residual scale. The resulting variance is
}
\begin{equation}
\sigma_k^2=\sigma_{\mathrm{exp},k}^2+\sigma_{\mathrm{mod},k}^2=\sigma_{\mathrm{exp},k}^2+f^2 z_k^2(t,\boldsymbol{\psi}).
\end{equation}

{
The likelihood assumes independence of the total residuals, including both measurement error and the additional model-error term:
}
\begin{equation}
p(\mathbf{z}^{\mathrm{exp}}|\boldsymbol{\psi})=\prod_{k=1}^{N}\frac{1}{\sqrt{2\pi\left(\sigma_{\mathrm{exp},k}^2+f^2 z_k^2(t,\boldsymbol{\psi})\right)}}\exp\left[-\frac{1}{2}\frac{\left(z_k^{\mathrm{exp}}-z_k(t,\boldsymbol{\psi})\right)^2}{\sigma_{\mathrm{exp},k}^2+f^2 z_k^2(t,\boldsymbol{\psi})}\right],
\end{equation}
where $N$ is the total number of observations.

The posterior distribution is obtained through Bayes' theorem,
\begin{equation}
p(\boldsymbol{\psi}|\mathbf{z}^{\mathrm{exp}})\propto p(\boldsymbol{\psi})\,p(\mathbf{z}^{\mathrm{exp}}|\boldsymbol{\psi}),
\end{equation}
where $p(\boldsymbol{\psi})$ denotes the prior distribution.

{
The residual model assigns a standard deviation proportional to the predicted output. With a common scale $f$, larger predicted magnitudes allow larger absolute residuals, while the fractional residual scale remains constant across the observations included in the likelihood. This heteroscedastic representation avoids introducing a separate discrepancy function at every time and measurement location. The scale is inferred jointly with the physical parameters, allowing the likelihood to accommodate mismatch beyond the assigned measurement errors without attributing all of it to changes in physical parameters.

This simplification also limits the interpretation of the posterior. A single fractional scale may not describe every stage of the transient equally well, and the diagonal covariance excludes temporal and cross-output residual correlations. Correlated observations treated as independent can overstate the effective information in the data and produce overly concentrated parameter distributions. The present model retains an output-dependent variance for computational tractability; structured covariance or a Gaussian-process discrepancy model would be extensions for representing correlated residuals.
\par}

{
\subsection{Inference implementation}
Posterior sampling follows the BO--ENSS procedure used by Yao et al.~\cite{YAO2026140531}. The inferred ensemble is summarized through marginal and pairwise parameter distributions, sampled traces, and autocorrelation functions. Propagating the parameter samples through the coupled model provides the response ensembles used in the prior--posterior comparison.
\par}

\section{Results}

\subsection{Forward UQ Analysis  }

\begin{figure}[htbp]
    \centering
    \begin{subfigure}[b]{0.48\linewidth}
        \centering
        \includegraphics[width=\linewidth]{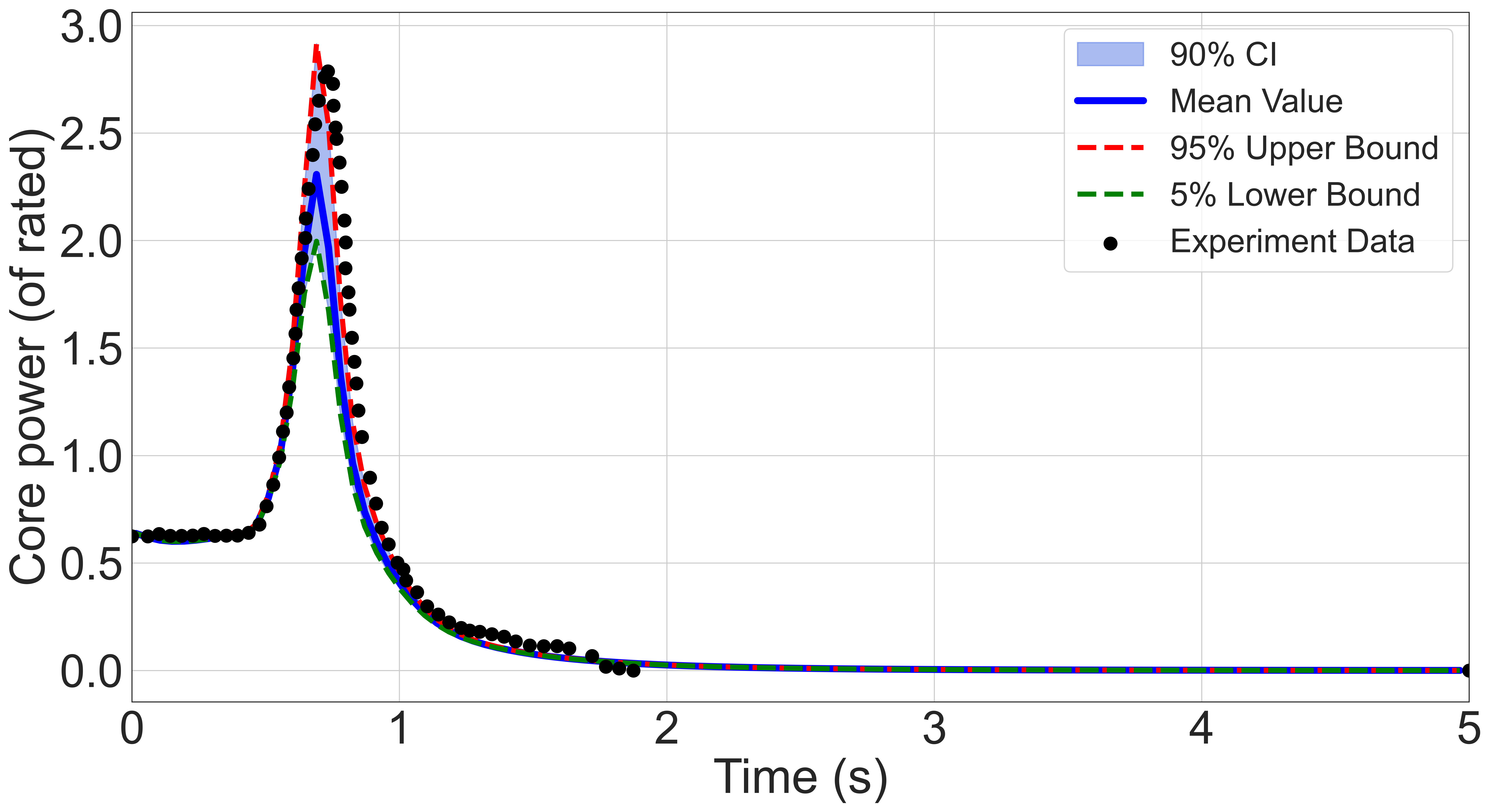}
        \caption{Core power (normalized to rated value) vs time}
        \label{fig:Core power FUQ}
    \end{subfigure}
    \hfill
    \begin{subfigure}[b]{0.48\linewidth}
        \centering
        \includegraphics[width=\linewidth]{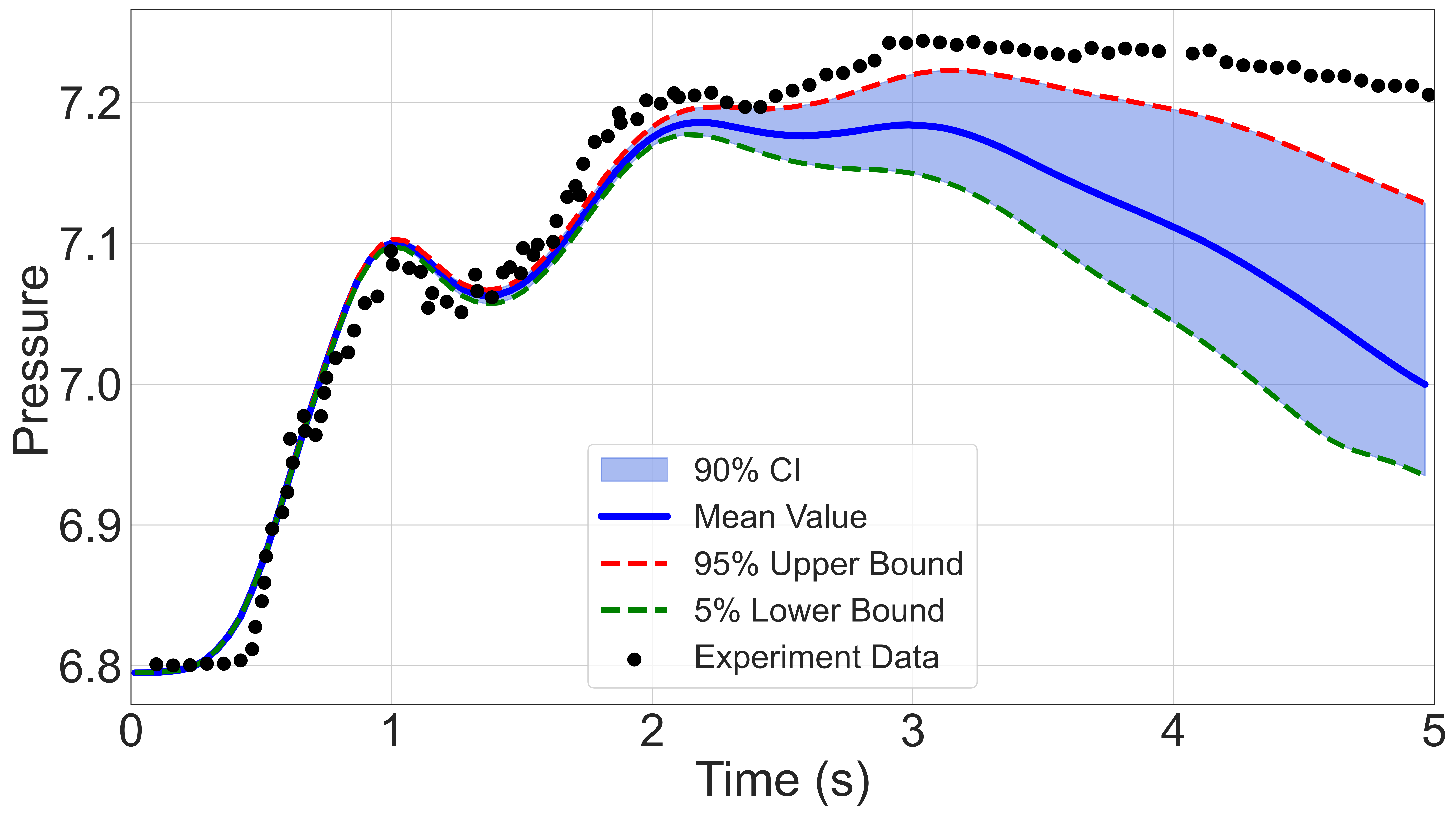}
        \caption{Pressure at the top of the reactor vessel vs time}
        \label{fig:pressure at the top FUQ}
    \end{subfigure}

    \caption{Observed data (black points) are shown along with the simulator output responses  (mean responses and 5th and 95th percentiles of these responses) for the core power [left panel], pressure at the top of the reactor vessel [right panels]. The prior uncertainty in the output responses corresponds to joint prior distributions for the physical parameters.}
    \label{fig:fuq}
\end{figure}
{
Figure~\ref{fig:fuq} shows that the assigned priors produce different levels of agreement for power and pressure. The mean power response lies below the measured peak, with peak observations near the upper edge of the pointwise interval. The pressure ensemble follows the initial rise and dip more closely, but its mean increasingly underpredicts the measurements after approximately 2~s. Several late observations lie above the upper envelope. Thus, the principal discrepancies concern the magnitude of the power excursion and the later pressure recovery, rather than a failure to reproduce the sequence of transient features. These differences provide the baseline for examining how calibration changes each response.
\par}

\subsection{Inverse UQ Analysis  }

\begin{figure}[htbp]
    \centering
    \begin{subfigure}[b]{0.48\linewidth}
        \centering
        \includegraphics[width=\linewidth]{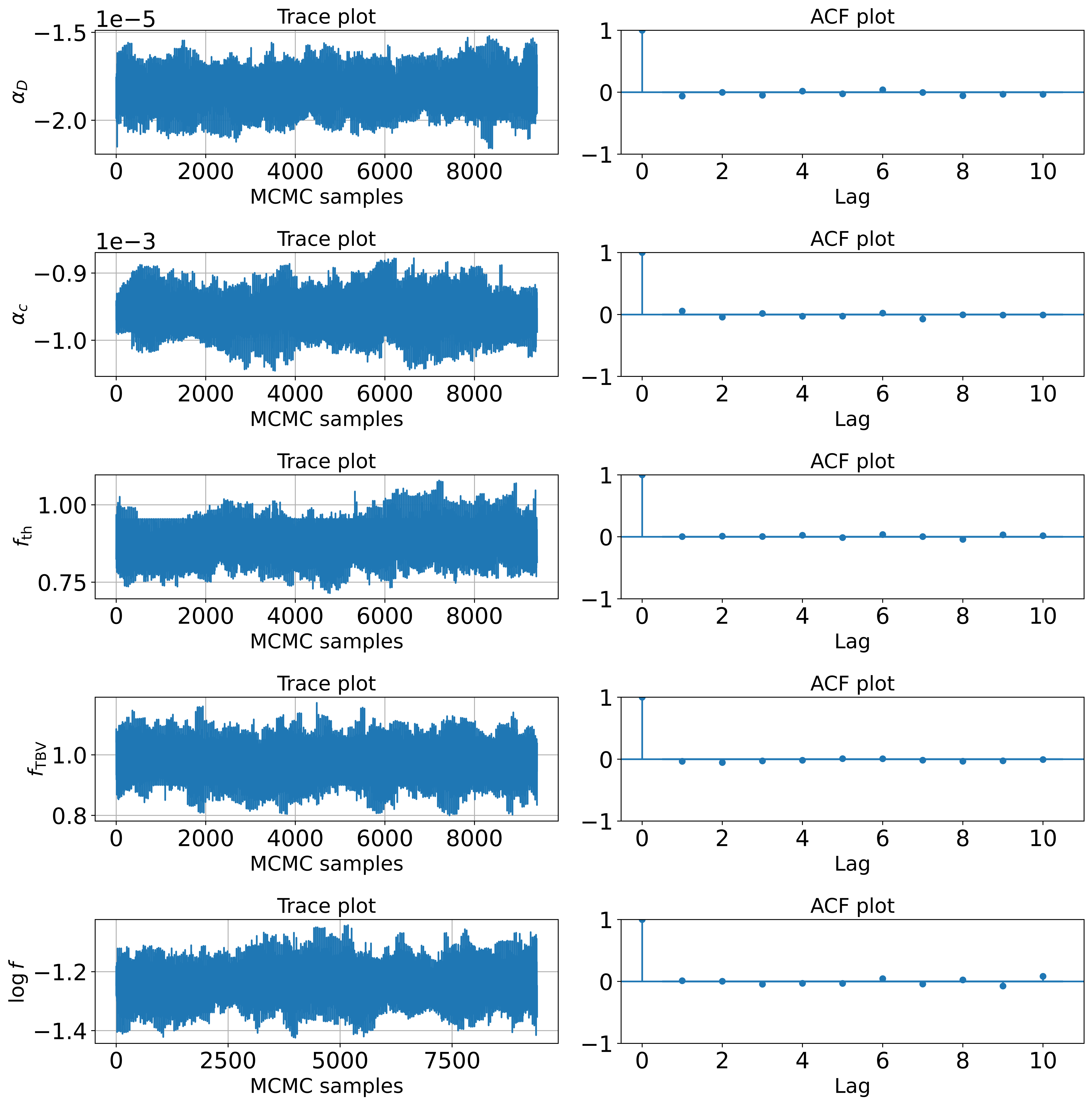}
        \caption{{Parameter traces and autocorrelation functions.}}
        \label{fig:trace plot}
    \end{subfigure}
    \hfill
    \begin{subfigure}[b]{0.48\linewidth}
        \centering
        \includegraphics[width=\linewidth]{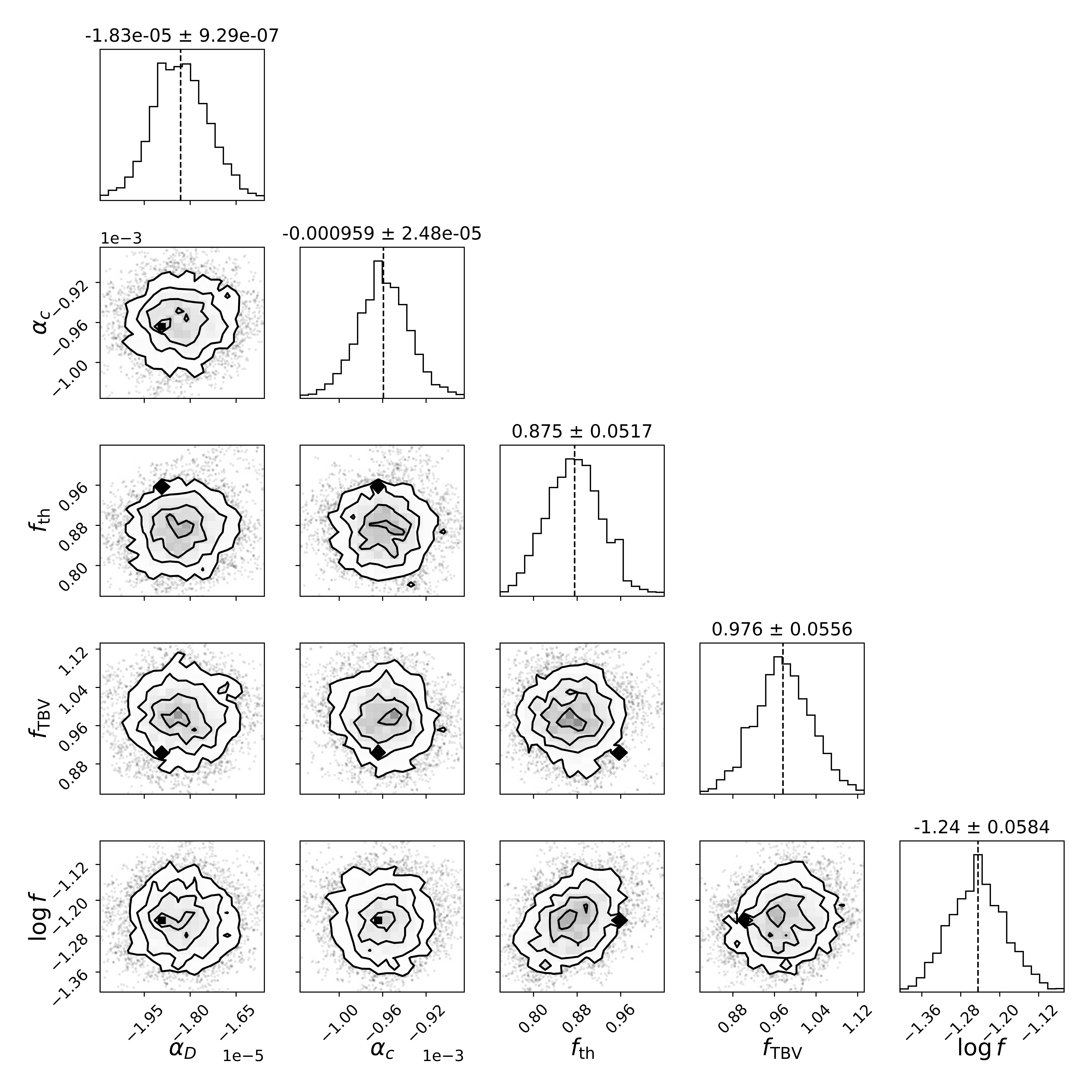}
        \caption{{Marginal and pairwise posterior parameter distributions.}}
        \label{fig:posterior}
    \end{subfigure}

    \caption{{Sampling traces and autocorrelation functions (left), and marginal and pairwise posterior distributions (right).}}
    \label{fig:IUQ posterior}
\end{figure}

{
Figure~\ref{fig:trace plot} shows the sampled parameter traces and their autocorrelation functions. The traces exhibit no obvious sustained drift over the displayed interval, and the autocorrelations decrease rapidly. The corresponding marginal and pairwise distributions in Fig.~\ref{fig:posterior} describe the parameter combinations represented by the sampled ensemble.

Several marginal distributions have a pronounced peak, while the pairwise contours show dependence among some parameters. This dependence is consistent with a coupled response in which feedback, heat transfer, and steam discharge can compensate for one another. Posterior concentration must therefore be interpreted together with the assigned priors and the joint distributions. The sampled logarithmic residual parameter is centered near $-1.24$; it characterizes the scale of mismatch in the likelihood rather than a directly measured model-error percentage.

The effect of these inferred parameter combinations is examined next by propagating them through the model and comparing the resulting power and pressure responses.
\par}

\begin{figure}[htbp]
    \centering
    \begin{subfigure}[b]{0.48\linewidth}
        \centering
        \includegraphics[width=\linewidth]{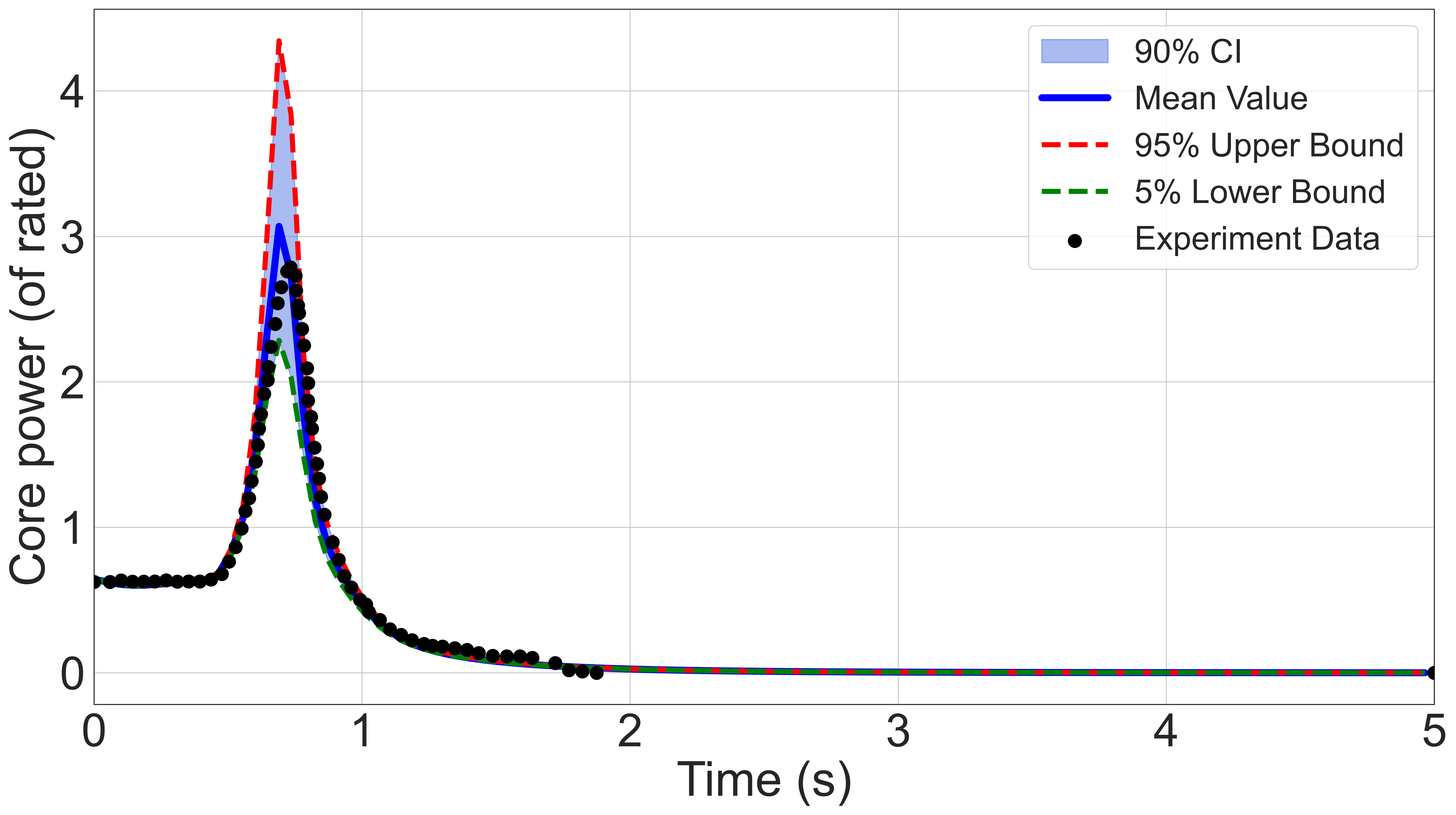}
        \caption{Core power (normalized to rated value) vs time}
        \label{fig:iuq power}
    \end{subfigure}
    \hfill
    \begin{subfigure}[b]{0.48\linewidth}
        \centering
        \includegraphics[width=\linewidth]{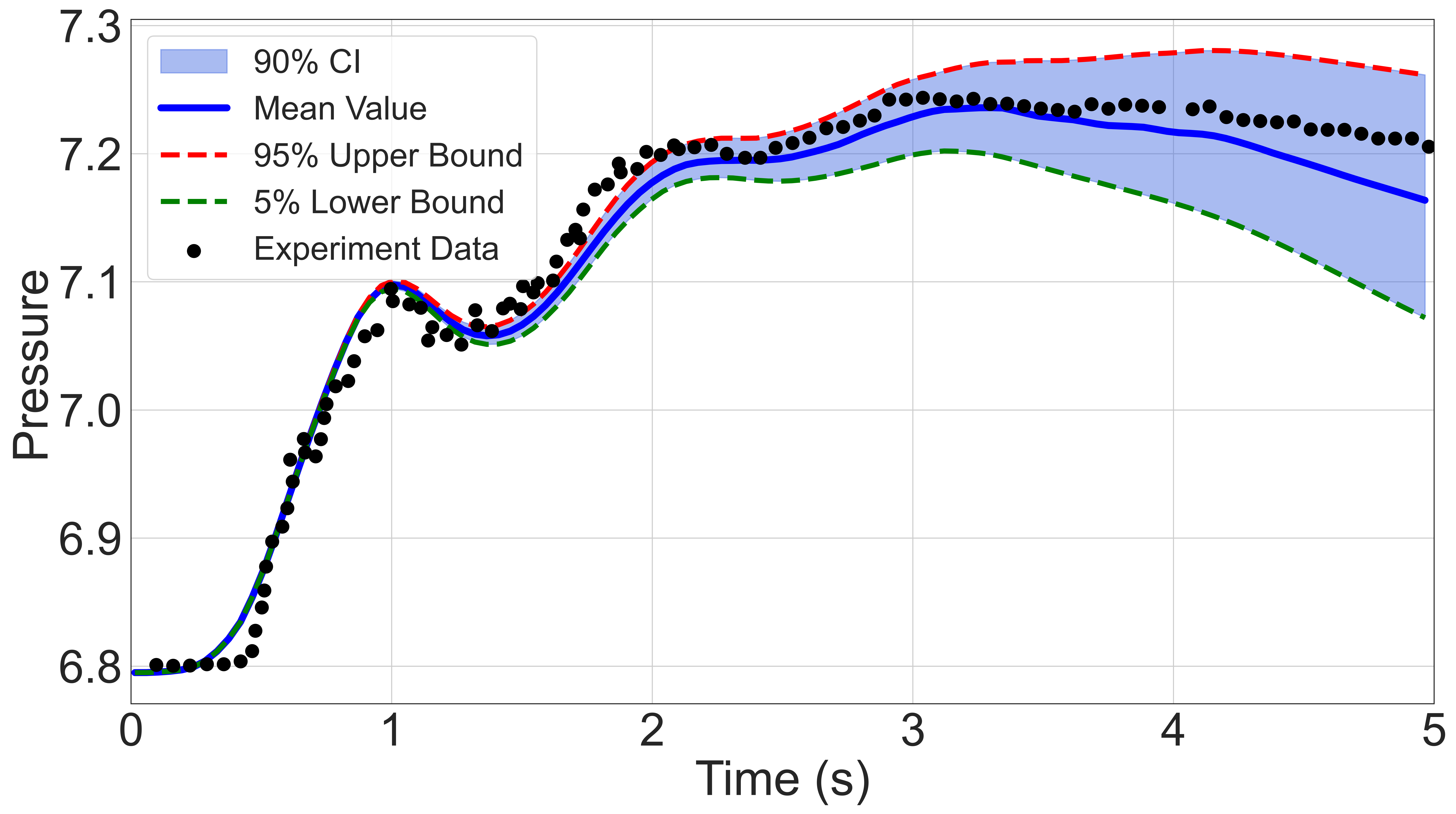}
        \caption{Pressure at the top of the reactor vessel vs time}
        \label{fig:iuq pressure inlet}
    \end{subfigure}

\caption{{Measured normalized core power (left) and vessel-top pressure (right), with the posterior response mean and pointwise 5th--95th percentile envelopes obtained by propagating parameter samples. These envelopes do not represent all sources of predictive uncertainty.}}
    \label{fig:IUQ output}
\end{figure}

{
The posterior response ensemble in Fig.~\ref{fig:IUQ output} improves agreement with vessel-pressure measurements, most clearly in the later interval where the prior ensemble underpredicted the data. The posterior mean moves toward the observations and the late-time interval contracts. Calibration therefore changes both the central pressure trajectory and the range of responses produced by the parameter ensemble.

The power response exhibits a different change. Its upper percentile rises near the peak and the interval becomes wider than the prior interval. The measured excursion can thus be accommodated through a broader range of peak responses even as the pressure responses become more concentrated. This contrast shows why the effect of IUQ must be assessed separately for each output and stage of the event.

The comparison includes time points withheld from the likelihood within TT2 and therefore assesses the response within the same transient. The plotted envelopes summarize propagated parameter uncertainty; they do not include all residual and measurement uncertainty represented in the likelihood. Their interpretation is correspondingly limited to the response variability generated by the inferred parameters.
\par}

\subsection{Comparison of results from different models}

\begin{figure}[htbp]
    \centering
    \begin{subfigure}[b]{0.48\linewidth}
        \centering
        \includegraphics[width=\linewidth]{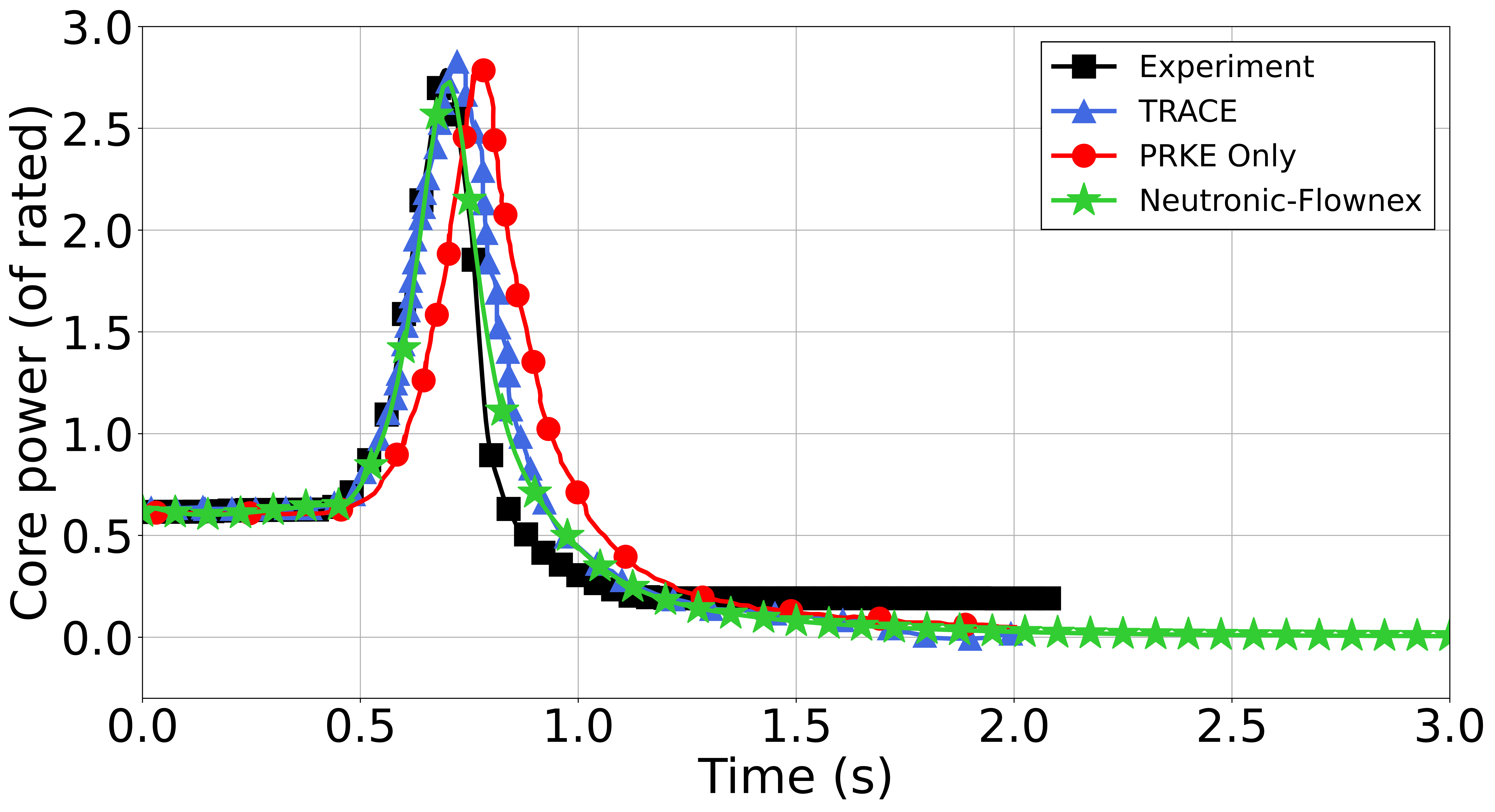}
        \caption{Core power (normalized to rated value) vs time}
        \label{fig:diff power}
    \end{subfigure}
    \hfill
    \begin{subfigure}[b]{0.48\linewidth}
        \centering
        \includegraphics[width=\linewidth]{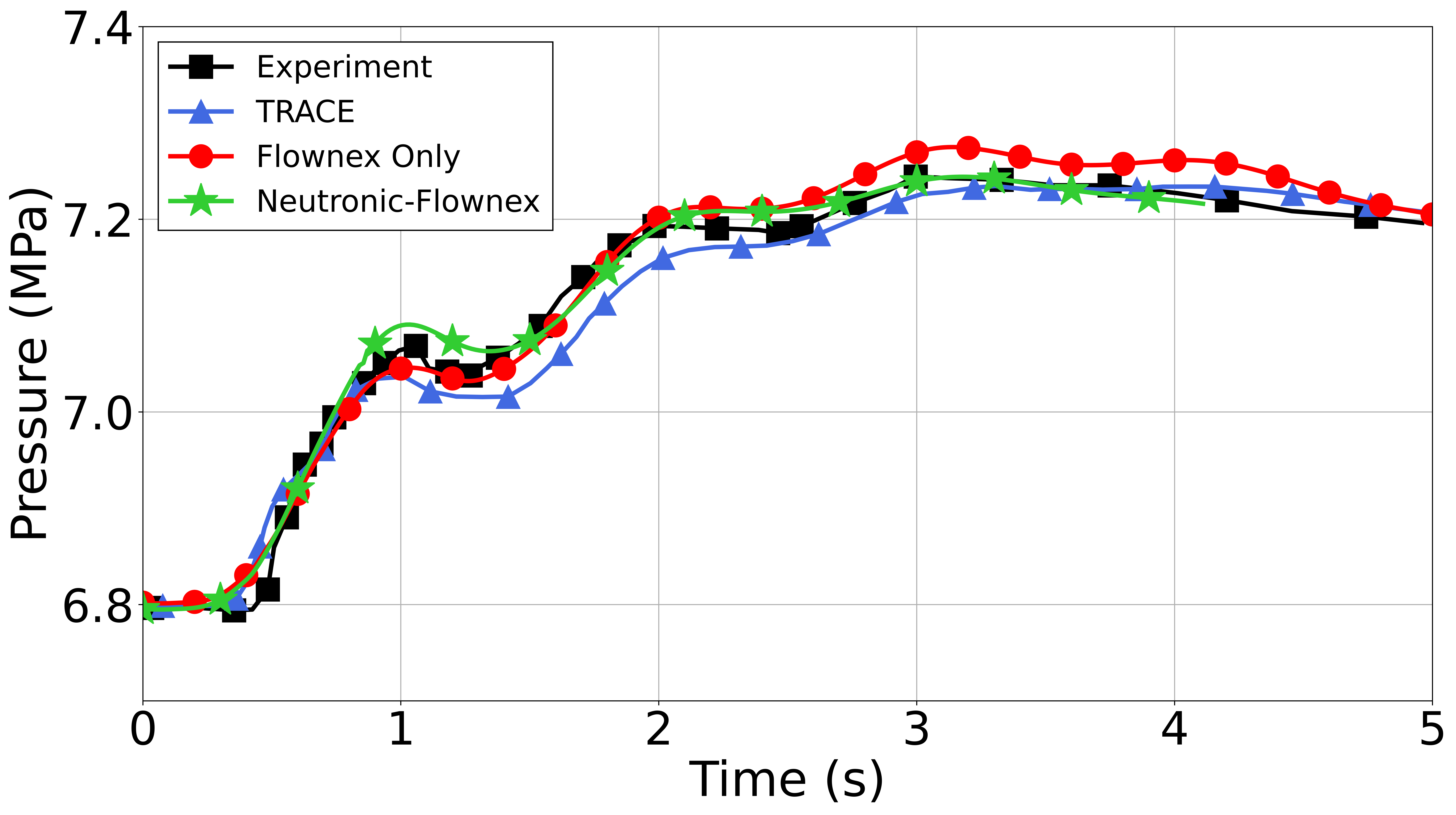}
        \caption{Pressure at the top of the reactor vessel vs time}
        \label{fig:diff pressure inlet}
    \end{subfigure}

    \caption{Comparison of key system outputs of different models.}
    \label{fig:diff output}
\end{figure}

{
Figure~\ref{fig:diff output} compares configurations that retain different parts of the coupling. Measured power is prescribed in the Flownex-only calculation, whereas thermal--hydraulic histories are supplied to the PRKE-only calculation. The coupled model exchanges states between the two solvers and is evaluated at the posterior mean parameter values. The TRACE curve provides an additional reference calculation.

All configurations reproduce the main transient features. The pressure curves differ around the first dip near 1~s and during the later recovery: the Flownex-only response is generally higher at later times, while the TRACE response is lower over parts of the event. The calibrated coupled trajectory follows the observations more closely over much of this interval. The power curves differ in the timing of the excursion and its subsequent decay. Taken together, the comparisons indicate that agreement in the power peak does not ensure the same pressure response.

The configurations use different prescribed inputs and calibration treatments, so the differences cannot be assigned to coupling alone. In addition, the coupled trajectory shown here is evaluated at mean parameter values, whereas Fig.~\ref{fig:IUQ output} averages the simulated responses over posterior samples. These quantities need not coincide for a nonlinear model. The following perturbation studies examine which inputs influence the features that differ between the configurations.
\par}

\subsection{Effects of parameter and valve-model variations}

\begin{figure}[htbp]
    \centering
    \begin{subfigure}[b]{0.48\linewidth}
        \centering
        \includegraphics[width=\linewidth]{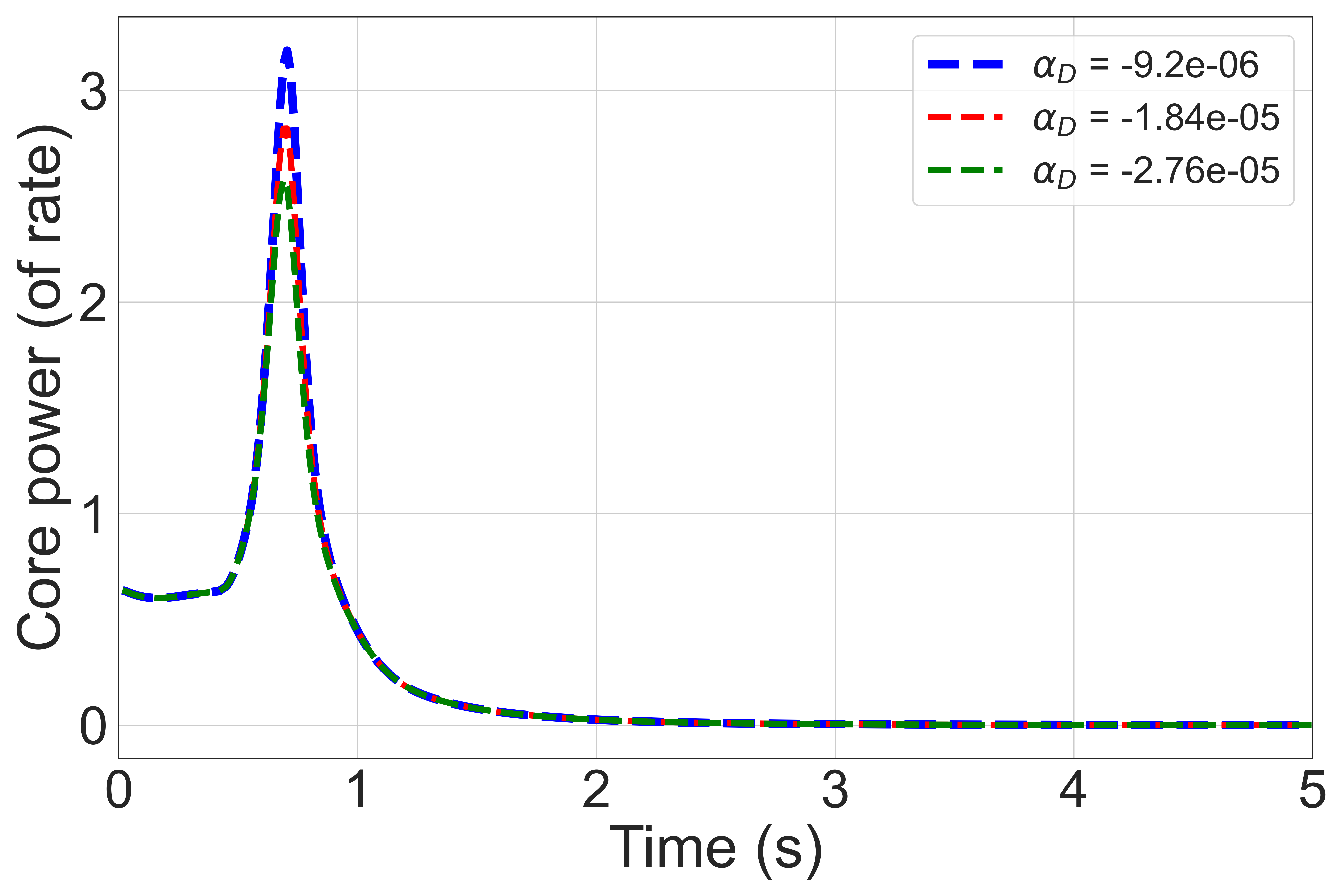}
        \caption{Core power (normalized to rated value) vs time}
        \label{fig:alpha_D_full power}
    \end{subfigure}
    \hfill
    \begin{subfigure}[b]{0.48\linewidth}
        \centering
        \includegraphics[width=\linewidth]{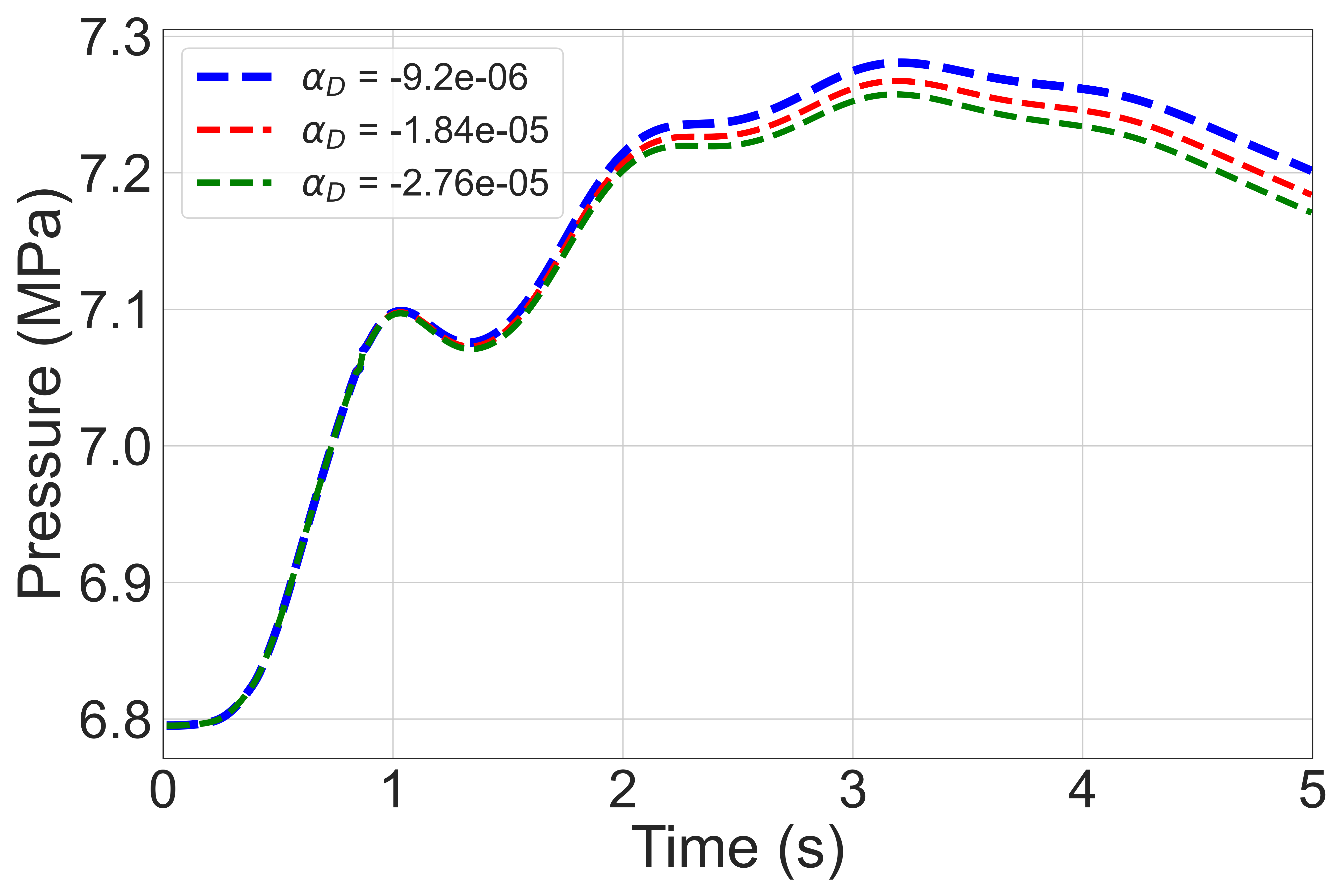}
        \caption{Pressure at the top of the reactor vessel vs time}
        \label{fig:alpha_D_full pressure}
    \end{subfigure}

    \caption{{Effect of $\alpha_D$ on normalized core power (left) and vessel-top pressure (right).}}
    \label{fig:alpha_D_full}
\end{figure}

{
One parameter is varied at a time while the remaining settings are held fixed. For the inferred parameters, the selected values are the posterior mean and 0.5 and 1.5 times that mean; the steam-line length multiplier is varied around its nominal value of one. These perturbations expose changes in the transient response over the selected ranges and are distinct from posterior credible intervals.

In Fig.~\ref{fig:alpha_D_full}, the most negative plotted Doppler coefficient produces the lowest power peak, while the least negative coefficient produces the largest excursion. This ordering is consistent with stronger negative fuel-temperature feedback limiting the power rise. The vessel-pressure curves are more closely grouped, with their differences becoming clearer after the initial rise. Over this perturbation range, the coefficient therefore affects the power excursion more visibly than the early vessel-pressure response.
\par}

\begin{figure}[htbp]
    \centering

    \begin{subfigure}[b]{0.48\linewidth}
        \centering
        \includegraphics[width=\linewidth]{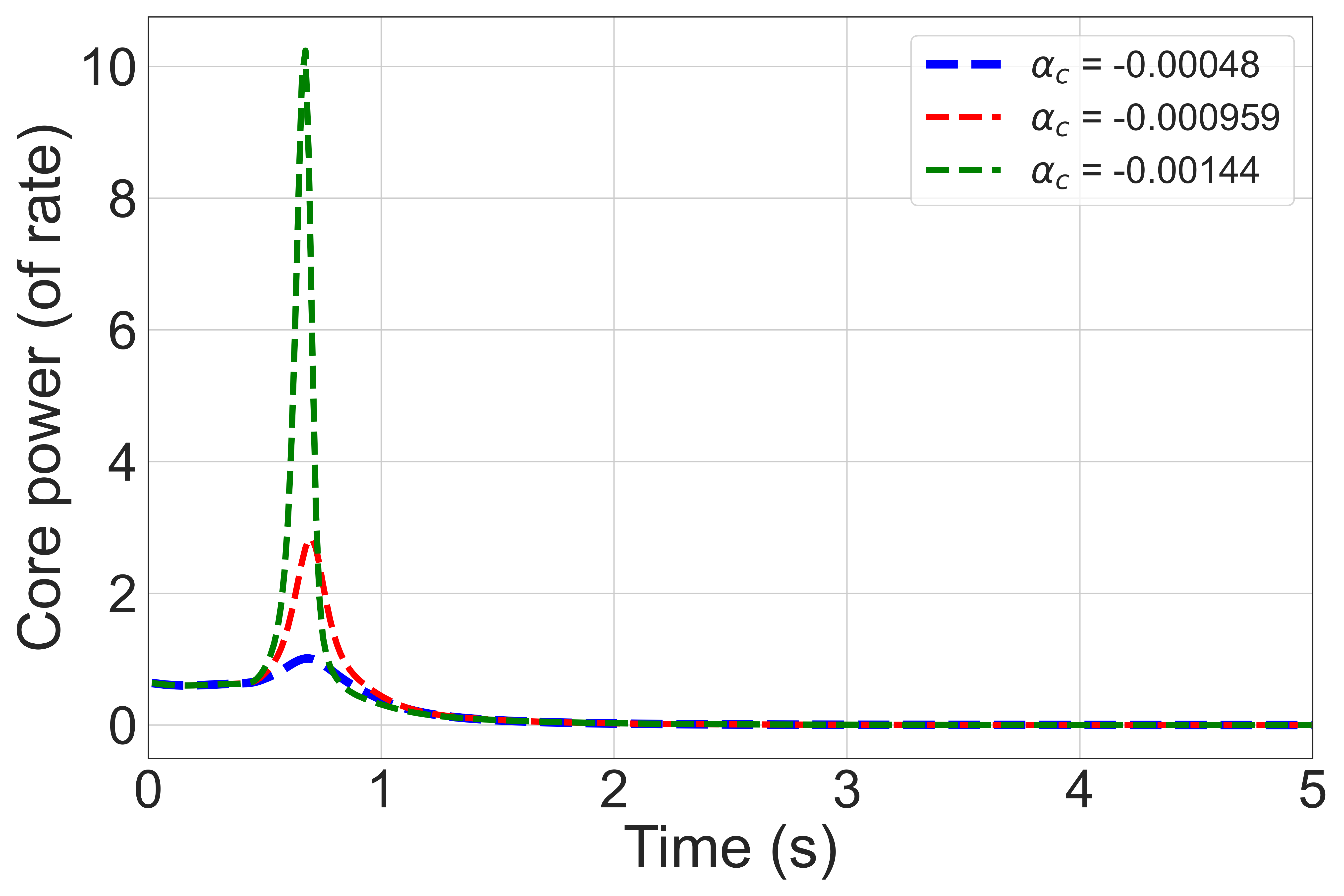}
        \caption{Core power (normalized to rated value) vs time}
        \label{fig:alpha_C_full power}
    \end{subfigure}
    \hfill
    \begin{subfigure}[b]{0.48\linewidth}
        \centering
        \includegraphics[width=\linewidth]{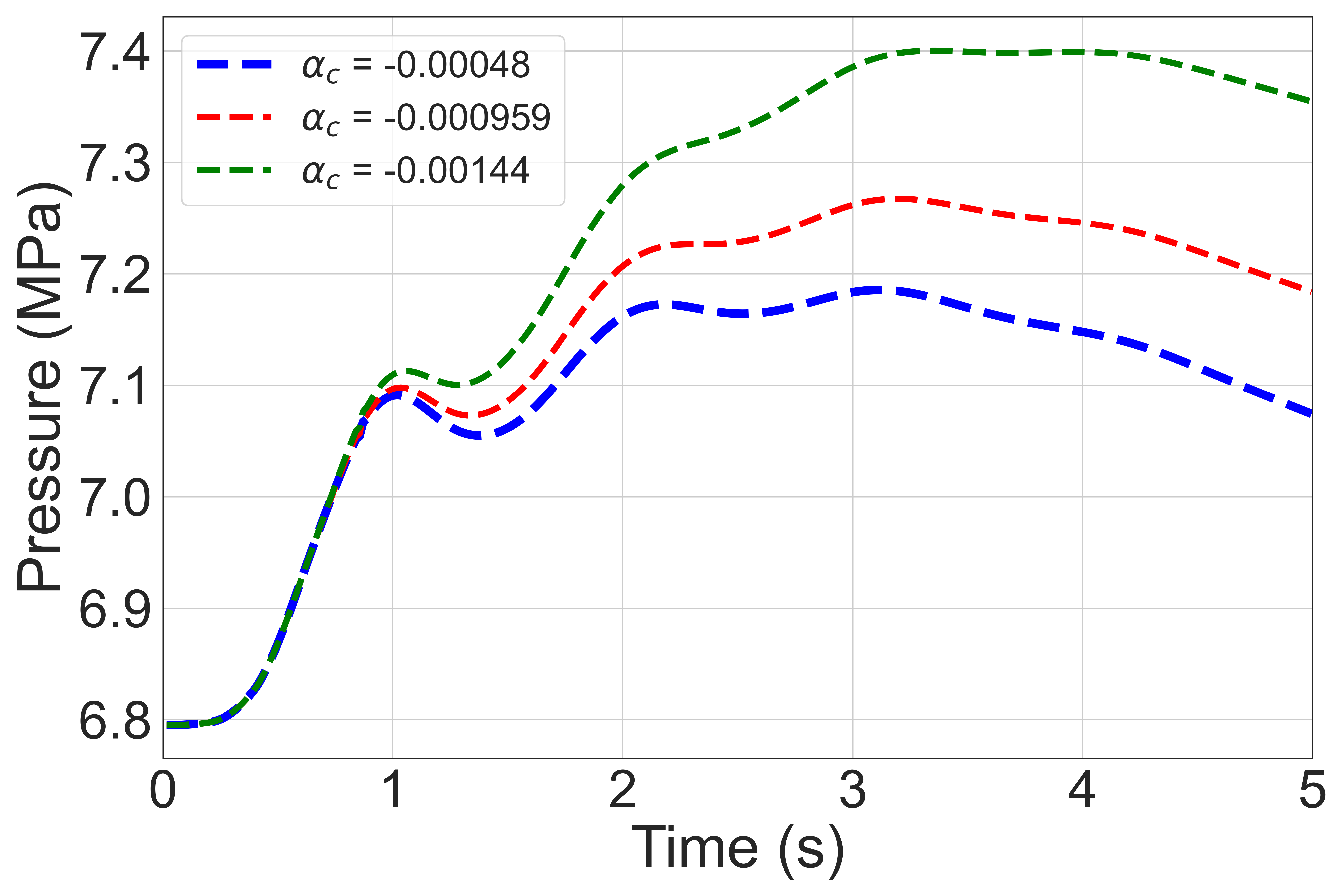}
        \caption{Pressure at the top of the reactor vessel vs time}
        \label{fig:alpha_C_full pressure}
    \end{subfigure}

    \caption{{Effect of $\alpha_c$ on normalized core power (left) and vessel-top pressure (right).}}
    \label{fig:alpha_C_full}
\end{figure}

{
The selected coolant-feedback settings produce a larger separation of the power peaks in Fig.~\ref{fig:alpha_C_full}. The more negative plotted values correspond to a higher power peak and higher later vessel pressure. The two outputs therefore change together over this range, unlike the smaller pressure changes observed in the Doppler-coefficient comparison. This result identifies the coolant-feedback setting as influential for both responses in the coupled calculation. Its physical interpretation depends on the coolant variable and sign convention used in the implemented feedback relation.
\par}

\begin{figure}[htbp]
    \centering
    \begin{subfigure}[b]{0.48\linewidth}
        \centering
        \includegraphics[width=\linewidth]{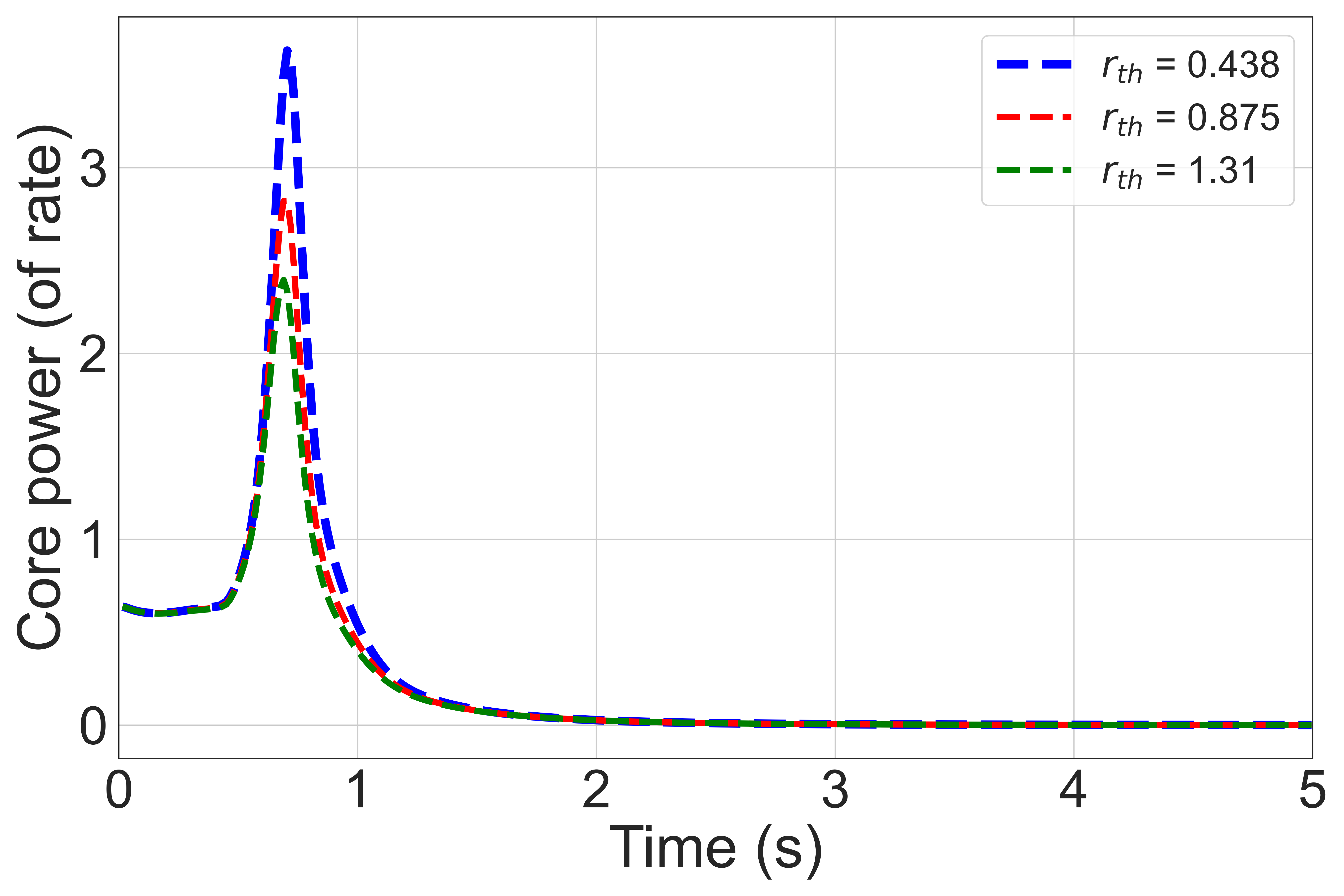}
        \caption{Core power (normalized to rated value) vs time}
        \label{fig:rth_full power}
    \end{subfigure}
    \hfill
    \begin{subfigure}[b]{0.48\linewidth}
        \centering
        \includegraphics[width=\linewidth]{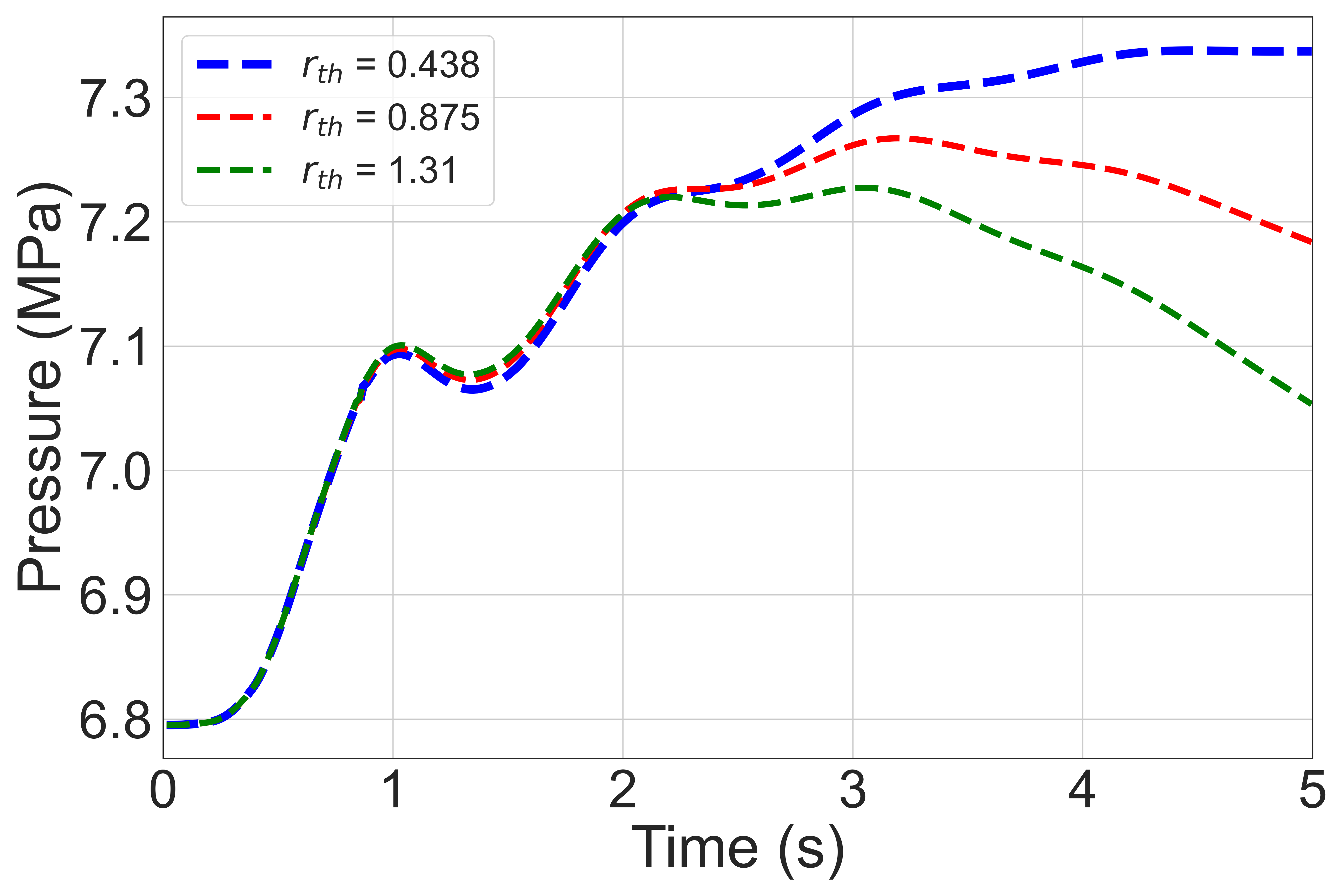}
        \caption{Pressure at the top of the reactor vessel vs time}
        \label{fig:rth_full pressure}
    \end{subfigure}

    \caption{{Effect of $r_{\mathrm{th}}$ on normalized core power (left) and vessel-top pressure (right).}}
    \label{fig:rth_full}
\end{figure}

{
Increasing $r_{\mathrm{th}}$ lowers the power peak in Fig.~\ref{fig:rth_full power}. The pressure responses remain close during the initial rise and separate more clearly after approximately 2~s, when the larger-resistance case gives the lower pressure. The separation in time is significant: the power excursion responds early, whereas the pressure difference develops during the subsequent evolution.

A larger fuel-to-coolant resistance can retain more energy in the fuel and raise its temperature, strengthening negative Doppler feedback. It also changes the rate of heat delivery to the coolant. These linked effects provide a physical explanation consistent with the reduced power peak and altered later pressure response. The pressure change reflects their combined action together with steam discharge; the plotted responses do not separate those contributions.
\par}

\begin{figure}[htbp]
    \centering
    \begin{subfigure}[b]{0.48\linewidth}
        \centering
        \includegraphics[width=\linewidth]{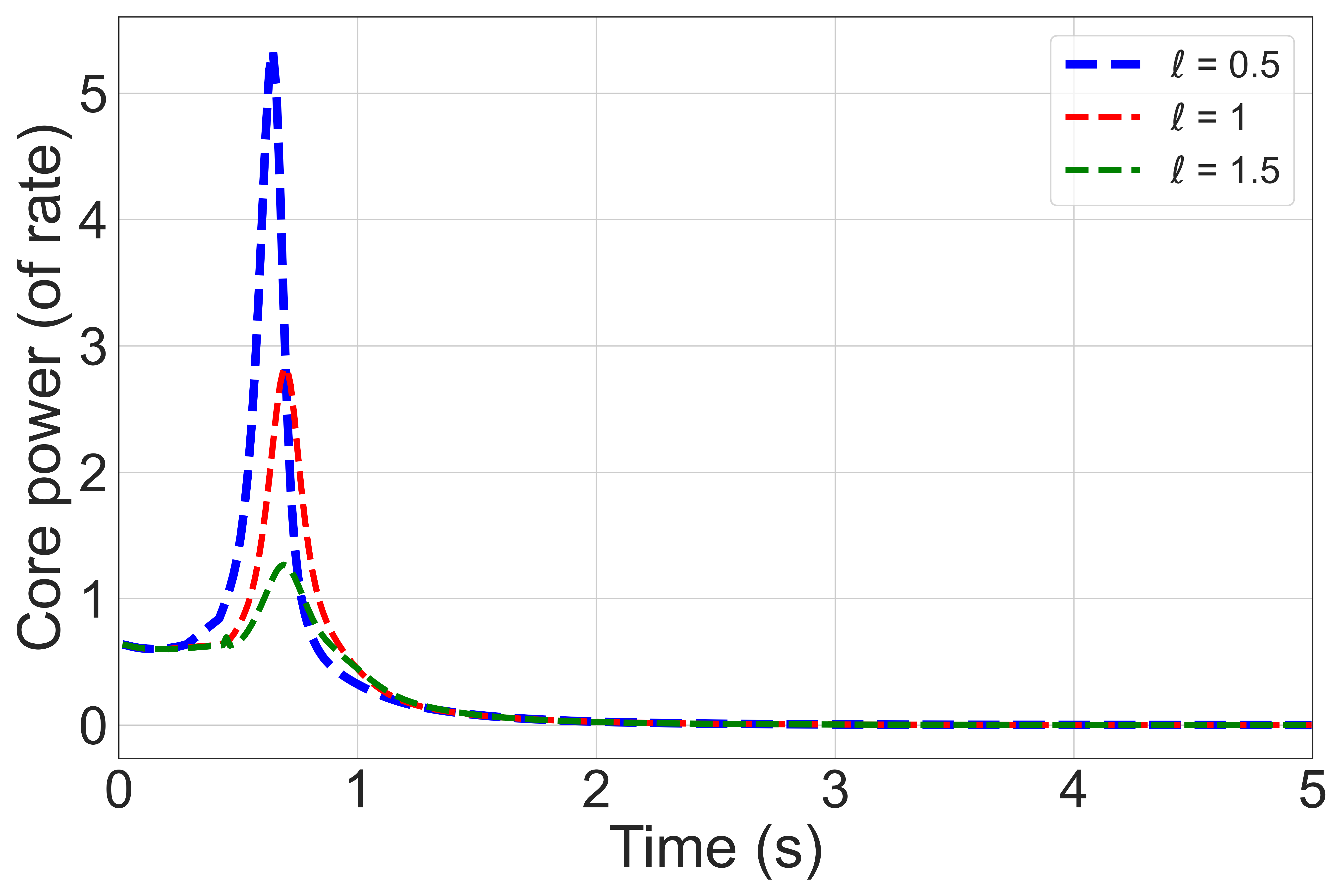}
        \caption{Core power (normalized to rated value) vs time}
        \label{fig:length_scale_full power}
    \end{subfigure}
    \hfill
    \begin{subfigure}[b]{0.48\linewidth}
        \centering
        \includegraphics[width=\linewidth]{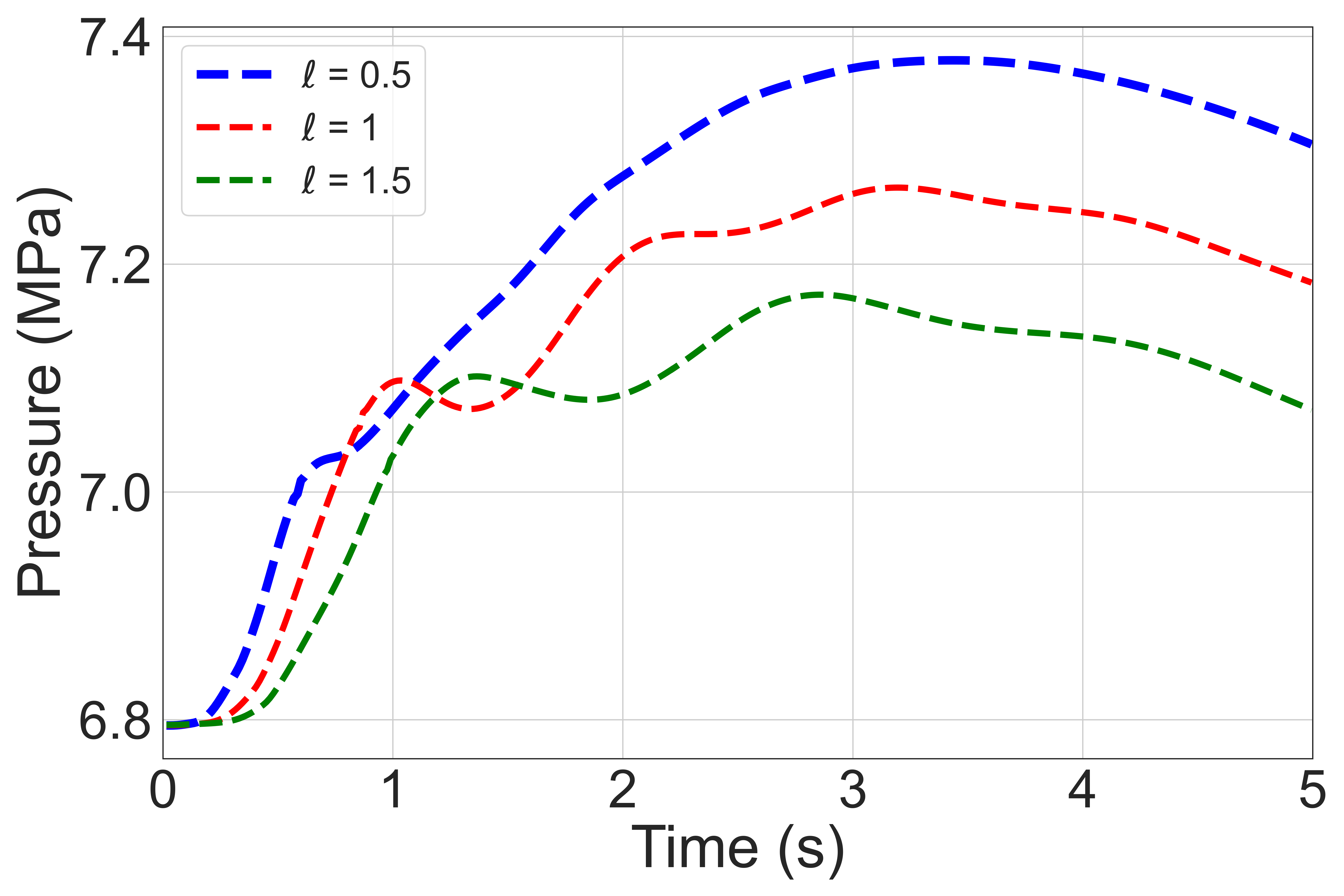}
        \caption{Pressure at the top of the reactor vessel vs time}
        \label{fig:length_scale_full pressure}
    \end{subfigure}

    \caption{{Effect of the steam-line length multiplier $\ell$ on normalized core power (left) and vessel-top pressure (right).}}
    \label{fig:length_scale_full}
\end{figure}

{
The multiplier $\ell$ changes the effective steam-line length between the vessel outlet and downstream valve. Increasing $\ell$ lowers the power peak, delays the initial vessel-pressure rise, and lowers the later pressure maximum in Fig.~\ref{fig:length_scale_full}. The timing and shape of the first pressure dip also change.

Steam-line length affects hydraulic losses, fluid inventory and inertia, and the travel of the valve-driven pressure disturbance. Its influence is therefore visible in timing as well as response magnitude. The associated power change connects this steam-system disturbance to the core through coolant feedback. The comparison illustrates why an effective line-length adjustment cannot be interpreted solely as a change in frictional resistance.
\par}

\begin{figure}[htbp]
    \centering
    \begin{subfigure}[b]{0.48\linewidth}
        \centering
        \includegraphics[width=\linewidth]{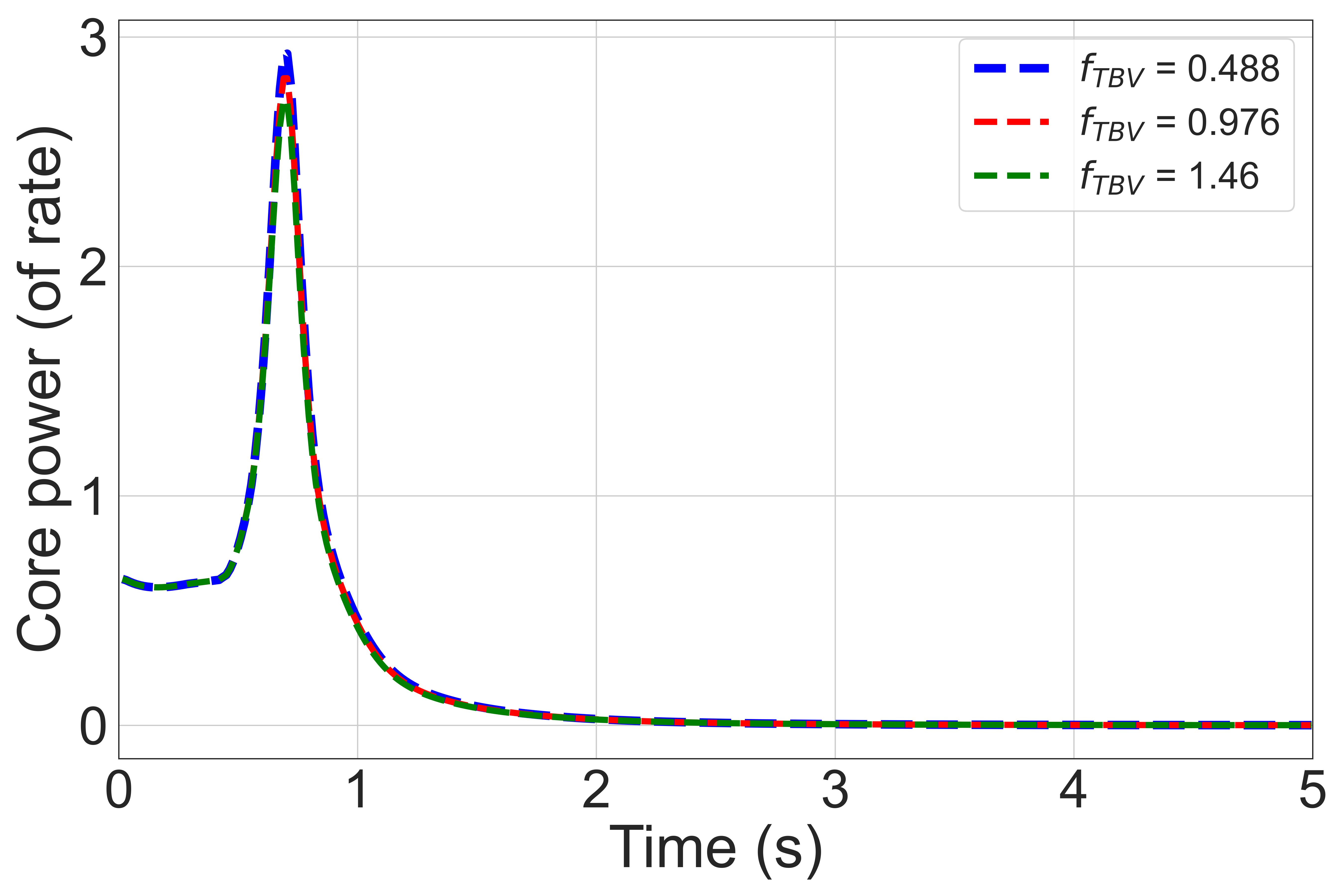}
        \caption{Core power (normalized to rated value) vs time}
        \label{fig:tbv_full power}
    \end{subfigure}
    \hfill
    \begin{subfigure}[b]{0.48\linewidth}
        \centering
        \includegraphics[width=\linewidth]{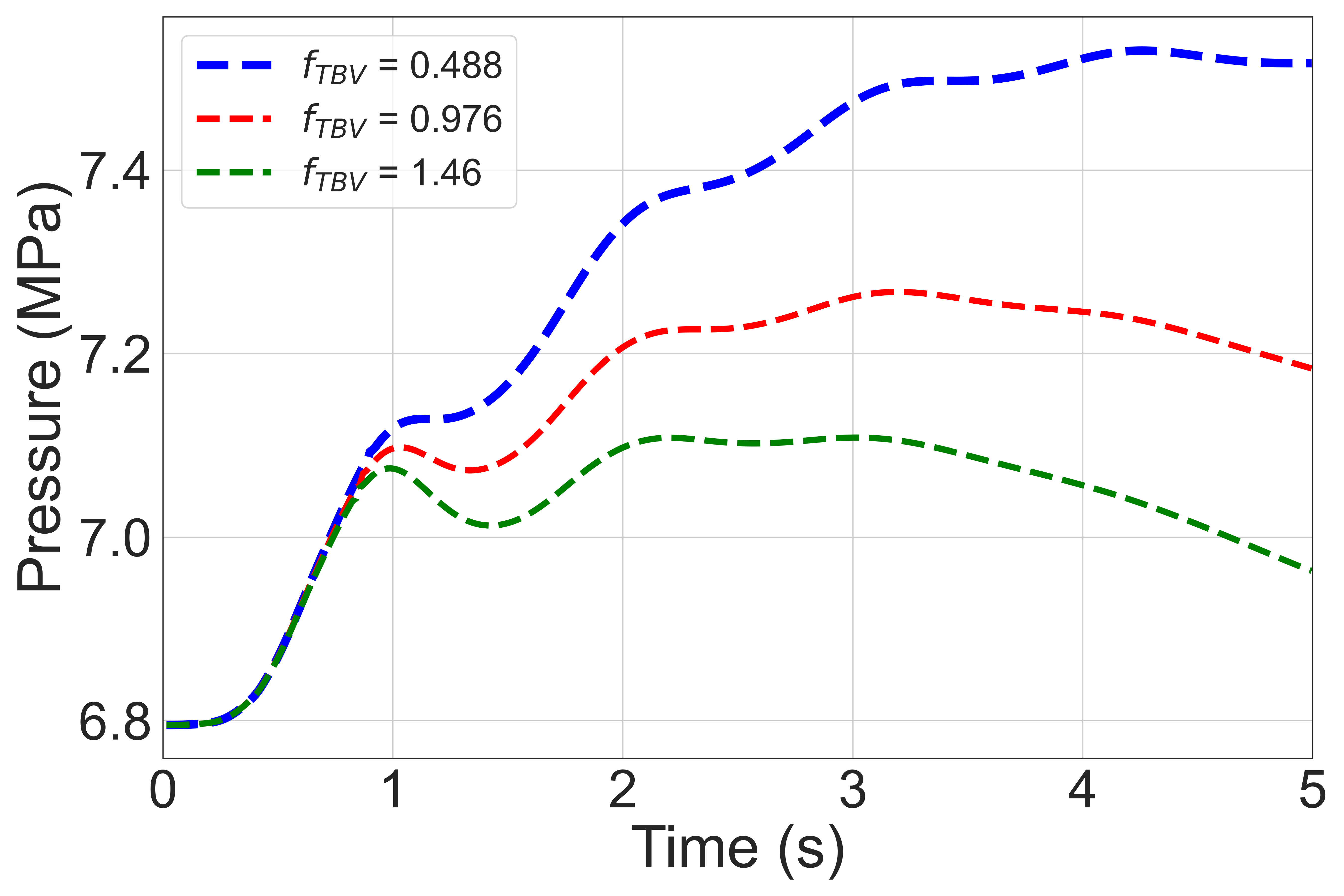}
        \caption{Pressure at the top of the reactor vessel vs time}
        \label{fig:tbv_full pressure}
    \end{subfigure}

    \caption{{Effect of $f_{\mathrm{TBV}}$ on normalized core power (left) and vessel-top pressure (right).}}
    \label{fig:tbv_full}
\end{figure}

{
The three bypass-valve settings produce closely grouped power curves, with a small separation near the peak, but a clearer change in vessel pressure (Fig.~\ref{fig:tbv_full}). Increasing the plotted multiplier deepens the first pressure dip and reduces the later pressure. The bypass-flow representation therefore has a more visible influence on pressure than on power over this range. This distinction also makes the pressure history useful for examining valve-related adjustments that would be difficult to assess from the power peak alone.
\par}

\begin{figure}[htbp]
    \centering
    \begin{subfigure}[b]{0.48\linewidth}
        \centering
        \includegraphics[width=\linewidth]{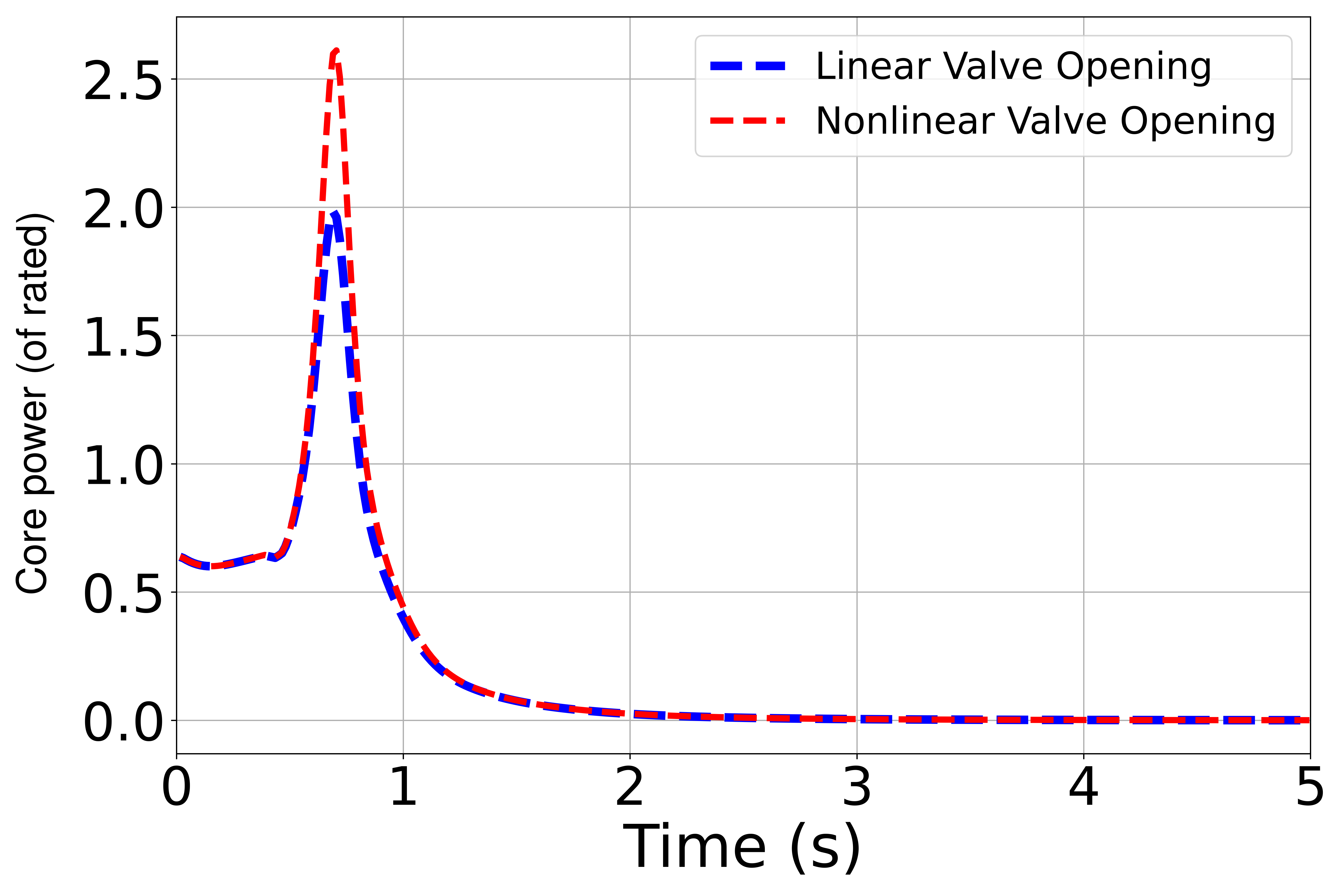}
        \caption{Core power (normalized to rated value) vs time}
        \label{fig:linear_vs_nonlinear power}
    \end{subfigure}
    \hfill
    \begin{subfigure}[b]{0.48\linewidth}
        \centering
        \includegraphics[width=\linewidth]{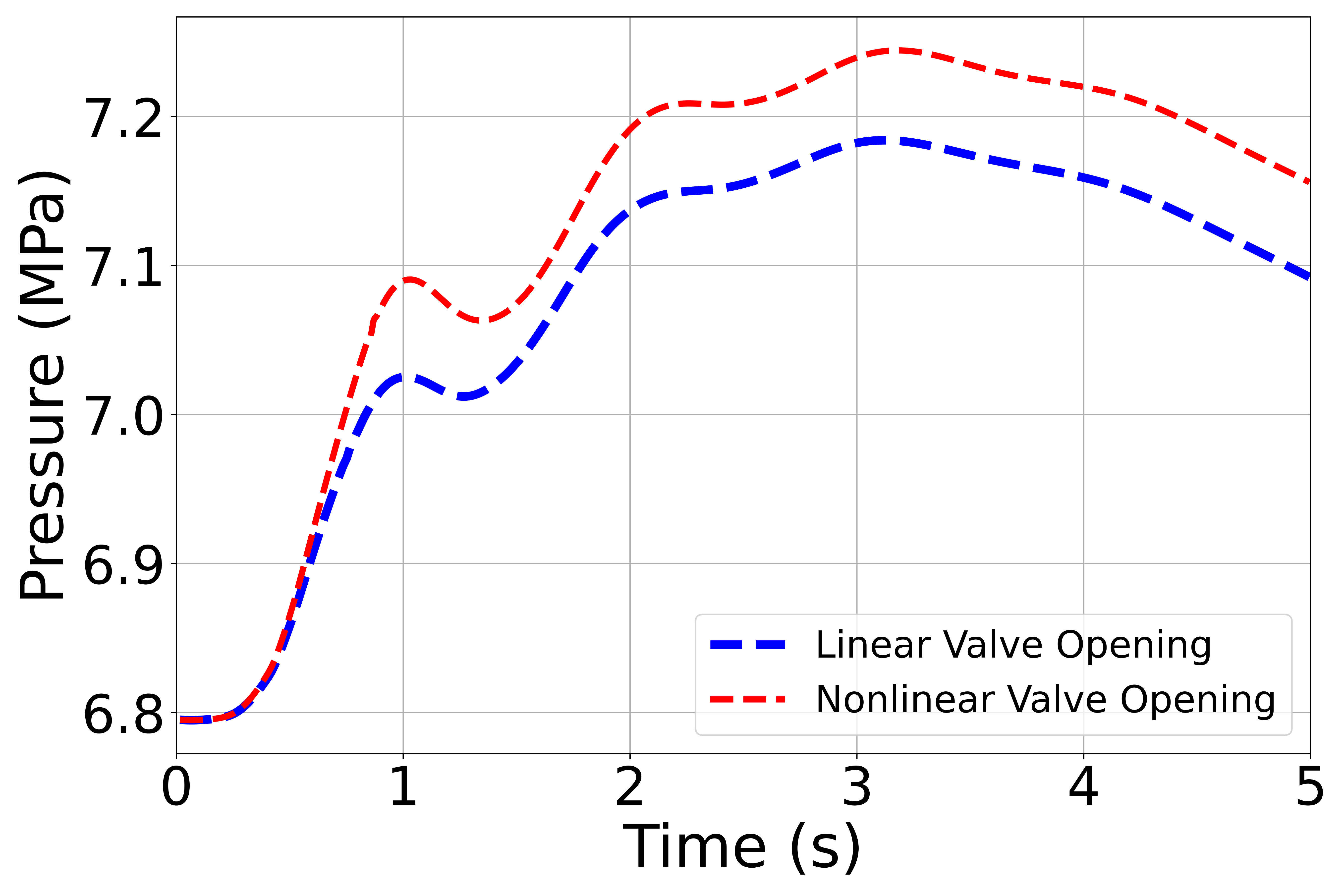}
        \caption{Pressure at the top of the reactor vessel vs time}
        \label{fig:linear_vs_nonlinear pressure}
    \end{subfigure}

\caption{{Effect of linear and exponential valve-opening profiles on normalized core power (left) and vessel-top pressure (right). Both profiles use the same opening interval and parameter settings; the exponential profile has $R=50$.}}
    \label{fig:linear_vs_nonlinear}
\end{figure}
{
Figure~\ref{fig:linear_vs_nonlinear} compares two prescribed valve-opening profiles at otherwise identical parameter settings. Both profiles increase from fully closed to fully open over the same interval. Defining the normalized elapsed time as $u=(t-t_{\mathrm{open}})/(t_{\mathrm{full}}-t_{\mathrm{open}})$, the prescribed opening fraction within this interval is
\begin{equation}
 g_{\mathrm{lin}}(u)=u, \qquad
 g_{\mathrm{exp}}(u)=\frac{R^u-1}{R-1}, \qquad 0\leq u\leq 1.
 \label{eq:valve-opening-profiles}
\end{equation}
The opening fraction is zero before $t_{\mathrm{open}}$ and unity after $t_{\mathrm{full}}$. The exponential profile is adopted as an engineering approximation, with the shape parameter $R=50$ selected by analogy with a commonly used rangeability ratio for equal-percentage valves. This choice defines the imposed opening history; it is not an OECD-prescribed valve characteristic. Relative to the linear profile, it gives slower opening early in the interval and faster opening near its end.

The linear case gives a lower power peak and lower vessel pressure, including a deeper first dip. The opening profile therefore affects both the hydraulic disturbance and the associated power response, even without changing the calibrated parameter values. These changes reflect the coupled discharge and reactivity-feedback response: the mass flow depends on the evolving pressure difference and fluid state as well as on the imposed opening.

The nonlinear opening profile is used in the reported calibration. Replacing it with the linear profile changes the response obtained from the same parameter values, so the inferred valve and feedback adjustments are conditional on the prescribed opening history. Because this comparison contains no experimental observations and neither case is recalibrated here, it establishes sensitivity to the opening profile rather than the predictive superiority of either case.
\par}

\section{Conclusion}

{
A Flownex SE thermal--hydraulic network coupled to six-group point kinetics was calibrated using the OECD BWR TT2 measurements. The analysis examined how inferred feedback, thermal-resistance, and bypass-valve parameters changed the calculated power and vessel-pressure responses under an output-dependent Gaussian residual model.

Calibration improved the later vessel-pressure response, moving the mean toward the measurements and narrowing the propagated interval. The interval around the power peak broadened instead. These different changes show that the benefit of calibration lies in the response features constrained by the observations, not in a uniform contraction of all output intervals.

The perturbation studies connected those features to different parts of the coupled model. Doppler feedback and thermal resistance affected the power excursion, while the influence of thermal resistance on pressure became clearer later in the event. Steam-line length changed pressure timing as well as magnitude, and bypass-valve settings produced a more visible change in pressure than in power. Replacing the valve formulation also changed both responses at fixed parameter values. These findings support interpreting the inferred parameters through the coupled transient response and the modeling assumptions under which calibration was performed.

The assessment concerns a spatially lumped kinetics model and one plant event. Evaluation at withheld TT2 times provides an internal check; transfer to other transients remains to be assessed. Further work should quantify response errors and interval coverage under alternative residual and valve models, using independent transient data where available.
\par}

\section*{CRediT authorship contribution statement}
Zikang Yao: Writing – original draft, Formal analysis, Methodology, Investigation, Visualization, Data curation.
Eugene Yee: Supervision, Conceptualization, Writing – review \& editing, Resources, Validation.
Fue-Sang Lien: Funding acquisition, Project administration, Supervision, Writing – review \& editing.

\section*{Declaration of competing interest}
The authors declare that they have no known competing financial interests or personal relationships that could have appeared to influence the work reported in this paper.

\section*{Acknowledgments}
We acknowledge the support of the Natural Sciences and Engineering Research Council of Canada (NSERC) and Canadian Nuclear Safety Commission (CNSC), [funding reference number ALLRP 580447-2022].

\section*{Data availability}
The authors do not have permission to share data.

\bibliographystyle{elsarticle-num}

\bibliography{references-oecd-reviewed}

\end{document}